\documentclass[aps,pra,twocolumn,amssymb,amsmath,10pt,showkeys,floatfix]{revtex4-2}

\usepackage{amsmath,amssymb,bm}
\usepackage{amsthm}
\newtheorem{proposition}{Proposition}
\newtheorem{corollary}{Corollary}
\usepackage{graphicx}
\usepackage{booktabs}
\usepackage[caption=false]{subfig}
\usepackage{comment}
\usepackage[flushleft]{threeparttable} 

\begin{document}
\setlength{\parskip}{0pt}
\setlength{\textfloatsep}{8pt}
\setlength{\intextsep}{8pt}

\title{Quantum Information Geometry of State Trajectories}

\author{Anders M.~Buvarp}
\email{Email: anders.buvarp@ntnu.no}
\affiliation{Department of Electronic Systems,
Norwegian University of Science and Technology,
Trondheim, Norway}

\author{Stefan Werner}
\email{Email: stefan.werner@ntnu.no}
\affiliation{Department of Electronic Systems,
Norwegian University of Science and Technology,
Trondheim, Norway}
\affiliation{Department of Information and Communications Engineering,
Aalto University, 00076 Espoo, Finland}

\date{\today}

\begin{abstract}
Quantum channels modify the distinguishability of encoded
quantum states, with information loss that can depend on
direction within the state manifold. We investigate
channel-dependent information geometry using continuous
encoding trajectories of pure qutrit states. Local
distinguishability is characterized by quantum Fisher
information (QFI), while global distinguishability is
measured by the minimum trace distance between states
associated with sufficiently separated information
parameters. Trajectories are optimized under a common
input-state QFI path length constraint and evaluated
across channels with matched mean directional QFI ratios
but different anisotropic properties. 
Within the investigated $11$-parameter trajectory family,
channel specific optimization improves global
distinguishability relative to the unrotated depolarizing-channel
reference. At $\lambda=0.9$ and $\delta=0.1$,
the minimum trace distance increases by $41.9\%$,
while integrated local QFI increases by only $0.20\%$.
A fixed $SU(3)$ rotation of the reference trajectory
increases the combined objective by $30.5\%$ relative
to the channel specific solution, with a substantial
contribution from local QFI. Objective weight and
cross-channel comparisons further reveal that local
sensitivity and global distinguishability are
complementary design criteria.  Theoretical bounds clarify the relationship between QFI path length and global state
separation without guaranteeing positive distinguishability from local geometry alone.
\end{abstract}

\keywords{Quantum Fisher information, trace distance, quantum channels, qutrit, information geometry, encoding trajectories}

\maketitle

\section{Introduction}
\label{sec:introduction}

The ability to distinguish quantum states determines how reliably
information can be encoded, transmitted, and recovered in a quantum
system \cite{Helstrom1976,Fuchs1999,Watrous2018}.
Quantum noise generally reduces state distinguishability, but its
effect depends on the channel and the encoded states. In particular,
a channel may preserve distinguishability along some directions in
state space more effectively than others, thereby modifying the
information geometry of the output states.

Quantum information geometry characterizes local state
distinguishability
\cite{Braunstein1994,Petz1996,Petz2011,Bengtsson2017,Paris2009}.
The quantum Fisher information (QFI) defines a metric on a
parameterized family of quantum states and quantifies sensitivity
to infinitesimal parameter changes \cite{Liu2020}.
For a noisy state family, comparing the QFI metrics before and
after the channel reveals how local distinguishability changes
along different tangent directions \cite{Fujiwara2008}.

Local distinguishability, however, does not fully characterize
an encoding \cite{Braunstein1994,Fuchs1999}.
When a continuous information variable is encoded as a
trajectory of quantum states, widely separated parameter
values may correspond to nearby states despite favorable
local QFI. This distinction between local sensitivity and
finite state separation is also relevant to geometric
bounds on quantum evolution
\cite{Anandan1990,Taddei2013,Deffner2017}.
Trajectory design must therefore account for both local
distinguishability and the separation between states
representing different information values.

Quantum noise can fundamentally alter the attainable precision
of quantum parameter estimation
\cite{Giovannetti2011,Escher2011,Demkowicz2012}.
Under suitable noise conditions, quantum error correction
can recover Heisenberg scaling~\cite{Zhou2018},
demonstrating the importance of channel-dependent probe
design and protection. For multiparameter estimation,
the directional structure of the QFI matrix determines
which parameter combinations remain estimable
\cite{Albarelli2020}.
Here, we investigate how channel-dependent changes in
quantum information geometry affect the distinguishability
and design of quantum state encoding trajectories.

Quantum estimation theory also addresses finite-parameter
distinguishability through Bayesian estimation and
quantum Ziv--Zakai bounds~\cite{Personick1971,Tsang2012}.
Here, we optimize continuous quantum state encoding
trajectories using integrated local QFI and minimum
finite-separation trace distance under a common
input state geometric constraint.

The present work builds on C3T codes~\cite{Anders2023,Anders2026},
which encode a continuous scalar variable as a curve on a
Riemannian manifold and exploit curvature and self-approach
distance for analog error correction with low decoding
latency. This geometric encoding principle originates
with Shannon~\cite{Shannon1949}, who identified the
tradeoff between improved small-noise accuracy from
longer curves and large errors caused by trajectory
self-approach. In the classical setting, the encoding
geometry is prescribed, and trajectory design seeks
to maintain separation between distinct information values.

We investigate whether a trajectory optimized for an
isotropic depolarizing channel remains suitable under
anisotropic noise, and whether channel specific trajectory
optimization improves global distinguishability relative
to this unrotated reference. The minimum trace-distance
objective and common input state QFI path length constraint
extend the geometric design principles of C3T codes to
quantum state trajectories.

We consider continuously parameterized pure qutrit states.
Qudits provide larger state spaces than qubits and are
available on several experimental platforms~\cite{Wang2020}.
The information variable is encoded as a trajectory on
the four-dimensional manifold $\mathbb{CP}^2$ of pure
qutrit states~\cite{Bengtsson2017}. Unlike the
two-dimensional Bloch sphere of pure qubit states,
$\mathbb{CP}^2$ has two population coordinates and two
relative phases, providing additional directions for
trajectory design under a fixed path length constraint.

We characterize local distinguishability using the QFI
metric and global distinguishability using the minimum
trace distance between states encoding sufficiently
separated parameter values. Trajectories are optimized
under a common input state QFI path length constraint,
allowing comparisons across different channels under
the same geometric budget.

We consider mixtures of depolarizing and dephasing
noise, calibrated to the same mean directional QFI
ratio over a fixed reference ensemble. This allows
us to compare channels with different anisotropic
properties under a common measure of average local
information loss. We compare channel specific trajectories with the
depolarizing channel reference and evaluate their
cross-channel performance.

The numerical results show that channel specific
optimization within the 11-parameter trajectory family
can substantially improve global distinguishability
despite matched mean directional QFI ratios and equal
geometric budgets. The improvement is dominated by
increased separation between states encoding widely
separated information values, while integrated local
QFI changes little. A fixed unitary experiment further
shows that rotating the reference trajectory relative
to the channel can substantially increase output
local QFI while preserving the intrinsic input state
geometry. Hence, trajectory optimization and
orientation relative to the channel provide
complementary design possibilities.

These findings establish the importance of distinguishing
local QFI sensitivity from global state separation when
designing quantum encodings under noise. They also
motivate further theoretical analysis of how
channel-induced changes in information geometry
influence trajectory design and whether the observed
advantages extend to other quantum channels.

\begin{figure}[t]
\centering
\includegraphics[width=\linewidth]{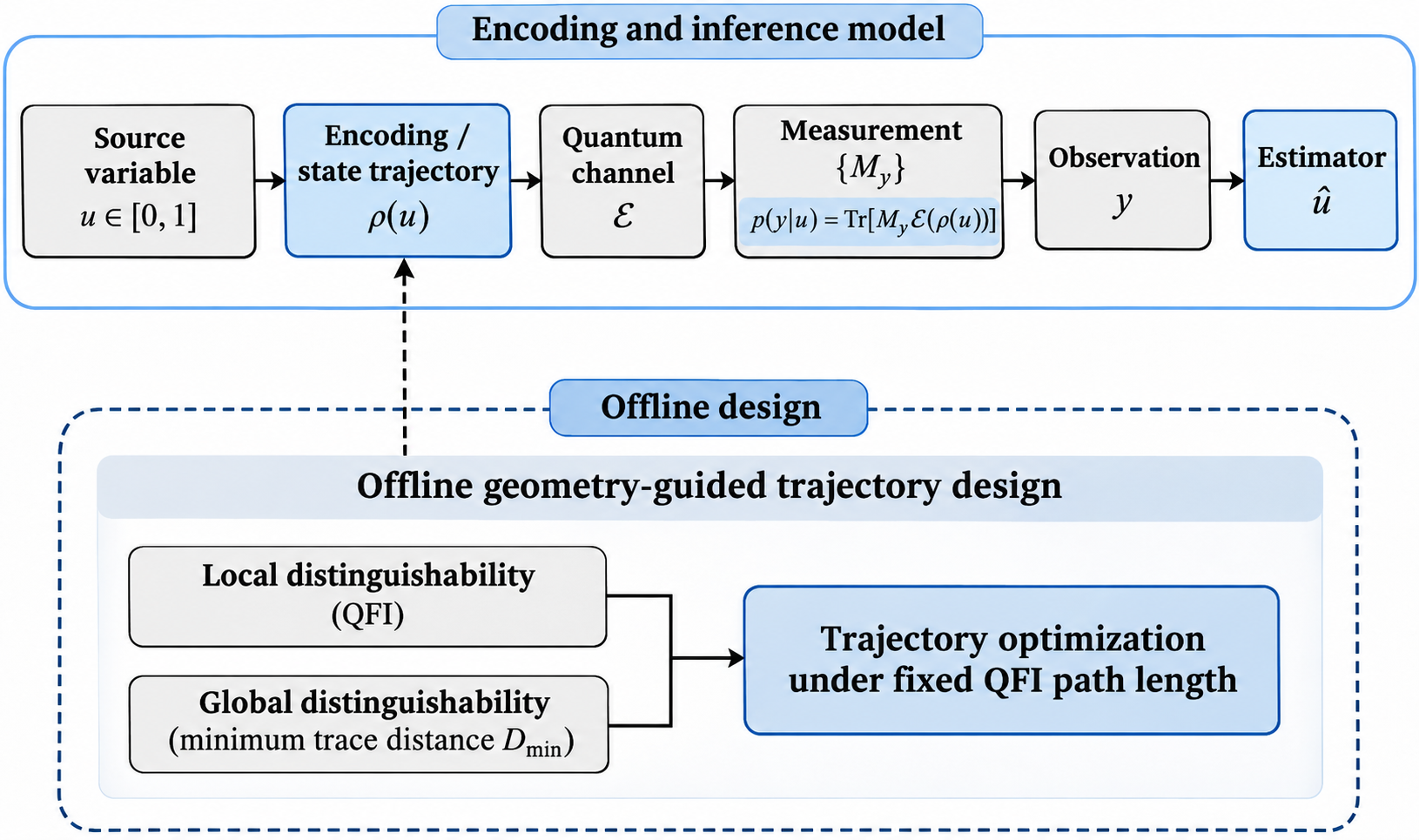}
\caption{Encoding and inference model with offline geometry-guided trajectory design. The information variable $u\in[0,1]$ is encoded into a quantum state trajectory $\rho(u)$ and passed through the quantum channel $\mathcal E$. A measurement $\{M_y\}$ produces an observation $y$ used to estimate $u$. The trajectory is optimized offline using integrated local QFI and minimum output-state trace distance under a fixed input-state QFI path length constraint.}
\label{fig:berg_system}
\end{figure}

Fig.~\ref{fig:berg_system} illustrates the encoding and inference model and the corresponding offline trajectory design. We map the information variable $u\in[0,1]$ to a quantum state $\rho(u)$. Following the quantum channel $\mathcal E$, a measurement $\{M_y\}$ produces an observation according to $p(y|u)=\operatorname{Tr}[M_y\mathcal E(\rho(u))]$, from which $u$ can be estimated. We design the encoding trajectory by optimizing integrated local QFI and minimum output-state trace distance under a fixed input-state QFI path length constraint.

\section{Mathematical Problem Formulation}
\label{sec:problem}

We formulate continuous scalar quantum state encoding as
trajectory optimization under a noisy quantum channel.
After defining the qutrit state family and channel model,
we introduce local QFI and global trace-distance objectives
and impose a fixed input state QFI path length constraint.

\subsection{Quantum state encoding}

Consider a scalar information variable $u\in[0,1]$
encoded into a smooth family of physically accessible
quantum states $\{\rho_x:x\in\mathcal M\}$, where
$\mathcal M$ parameterizes the accessible states.
An encoding trajectory $\gamma:[0,1]\to\mathcal M$
maps $u$ to the state $\rho_{\gamma(u)}$.

The QFI metric characterizes local distinguishability,
while trace distance quantifies finite state separation.
Both can be evaluated after a quantum channel acts on
the encoded states, allowing the formulation to apply
without prescribing a particular state manifold.

For the numerical investigation, we specialize to
pure qutrit states on $\mathbb{CP}^2$, with encoding
\begin{equation}
\rho(u)=|\psi(q(u))\rangle\langle\psi(q(u))|,
\label{eq:encoding}
\end{equation}
where $q(u)$ parameterizes the encoding trajectory.
A normalized pure qutrit state is represented as
\begin{equation}
\begin{aligned}
|\psi(q)\rangle
={}&\cos\alpha\,|0\rangle\\
&+\sin\alpha\cos\beta\,e^{-i\theta_1}|1\rangle\\
&+\sin\alpha\sin\beta\,e^{-i\theta_2}|2\rangle,
\end{aligned}
\label{eq:qutrit}
\end{equation}
with
\begin{equation}
q=(\alpha,\beta,\theta_1,\theta_2)^{\mathsf T}.
\end{equation}

The two population coordinates and two relative phases
provide local coordinates on the four-real-dimensional
manifold $\mathbb{CP}^2$, away from coordinate singularities.
The numerical investigation restricts these coordinates
to an admissible domain and a finite-dimensional trajectory
family specified in Sec.~\ref{sec:methodology}.

For a smooth trajectory $q(u)$, the density-matrix
derivative is
\begin{equation}
\dot\rho(u)
=
\sum_{k=1}^{4}
\frac{\partial\rho}{\partial q_k}
\dot q_k(u).
\label{eq:state_tangent}
\end{equation}

\subsection{Quantum channels and output states}

Let $\mathcal E$ denote a completely positive,
trace-preserving quantum channel acting on the
encoded state. The output state is
\begin{equation}
\rho_{\mathcal E}(u)
=
\mathcal E[\rho(u)].
\label{eq:channel_output}
\end{equation}
The channel maps the pure input state family to a
generally mixed output state family, potentially
altering its information geometry.

We consider the depolarizing channel~\cite{Nielsen2010}
\begin{equation}
\mathcal D_p(\rho)
=
(1-p)\rho+p\frac{I_3}{3},
\label{eq:depolarizing}
\end{equation}
and the computational-basis dephasing channel~\cite{Nielsen2010}
\begin{equation}
\mathcal Z_\eta(\rho)
=
\eta\rho+(1-\eta)\operatorname{diag}(\rho).
\label{eq:dephasing}
\end{equation}
Depolarization uniformly contracts trace distances,
whereas dephasing preserves diagonal populations and
suppresses off-diagonal coherences, producing
direction-dependent changes in distinguishability.

For the numerical investigation, we use
\begin{equation}
\mathcal E_{\lambda,p}(\rho)
=
(1-\lambda)\mathcal D_p(\rho)
+\lambda\mathcal Z_{\eta=0.5}(\rho),
\label{eq:channel_family}
\end{equation}
where $\lambda\in[0,1]$ and $p=p(\lambda)$ is calibrated
to maintain a prescribed mean directional QFI ratio
over a fixed reference ensemble. This matching controls
ensemble-average local QFI degradation, but does not
equate other channel distinguishability measures.

\subsection{Local quantum information geometry}

Let $F_{Q,\mathcal E}(q)$ denote the symmetric logarithmic
derivative QFI matrix of the channel output family
\cite{Liu2020,Albarelli2020}, expressed in the input state
coordinates, and let $F_{Q,0}(q)$ denote the input state
QFI matrix. For a trajectory tangent $\dot q(u)$,
the directional QFI is
\begin{equation}
f_{\mathcal E}(u)
=
\dot q(u)^{\mathsf T}
F_{Q,\mathcal E}(q(u))
\dot q(u).
\label{eq:directional_qfi}
\end{equation}
The integrated local distinguishability objective is
\begin{equation}
J_{\mathrm{local}}^{\mathcal E}[q]
=
\int_0^1
\dot q(u)^{\mathsf T}
F_{Q,\mathcal E}(q(u))
\dot q(u)\,du.
\label{eq:local_qfi_objective}
\end{equation}
We characterize channel-induced anisotropy through
the generalized eigenvalue problem
\begin{equation}
F_{Q,\mathcal E}(q)v_k
=
\mu_k(q)
F_{Q,0}(q)v_k.
\label{eq:qfi_generalized}
\end{equation}
Where $F_{Q,0}(q)$ is positive definite, the eigenvalues
$\mu_k(q)$ give the output-to-input QFI ratios along
the generalized principal directions. Equal eigenvalues
indicate direction-independent QFI preservation,
whereas unequal eigenvalues indicate anisotropic
contraction relative to the input state metric.

The generalized spectrum is invariant under nonsingular
reparameterizations of the local state family. Although
the eigenvectors depend on the chosen coordinates,
their associated tangent directions have a geometric
interpretation independent of those coordinates.

\subsection{Global distinguishability}

Local QFI characterizes infinitesimal distinguishability
but does not determine finite state separation. A
trajectory with large local QFI may approach itself,
causing distinct information values to correspond to
states with small trace distance. We therefore assess
global distinguishability through finite separations
between channel output states.

For two density matrices $\rho$ and $\sigma$, the
trace distance is
\begin{equation}
D_{\mathrm{tr}}(\rho,\sigma)
=
\frac12\|\rho-\sigma\|_1.
\label{eq:trace_distance}
\end{equation}
For a prescribed minimum parameter separation
$0<\delta\leq1$, define the global distinguishability
objective as
\begin{equation}
J_{\mathrm{global}}^{\mathcal E}[q]
=
\min_{\substack{0\leq u<v\leq 1\\
v-u\geq\delta}}
D_{\mathrm{tr}}
\left(
\rho_{\mathcal E}(u),
\rho_{\mathcal E}(v)
\right).
\label{eq:global_objective}
\end{equation}

The objective penalizes trajectories in which widely
separated information values correspond to nearby
quantum states, even when local QFI is favorable.
The numerical experiments use $\delta=0.1$ and
minimize over continuous parameter pairs rather
than a fixed evaluation grid.

\subsection{Geometric resource constraint}

We define the input state QFI path length as
\begin{equation}
L_0[q]
=
\int_0^1
\sqrt{
\dot q(u)^{\mathsf T}
F_{Q,0}(q(u))
\dot q(u)
}\,du.
\label{eq:clean_length}
\end{equation}
For pure states, $L_0[q]$ equals twice the
Fubini--Study length of the trajectory, a geometric
quantity relevant to quantum evolution and quantum
speed limits~\cite{Anandan1990,Deffner2017}.

The numerical optimization imposes
\begin{equation}
L_0[q]=L_{\mathrm{ref}},
\label{eq:length_constraint}
\end{equation}
where $L_{\mathrm{ref}}=12.21686622$ is the
length of the best saved trajectory from a preliminary
noiseless optimization with $A_\alpha,A_\beta\leq0.18$.
This value was held fixed when the amplitude bounds
were increased to $0.35$ and the continuous
finite-separation objective was introduced.

The equality constraint ensures equal input state
geometric length across channels. Unlike an inequality
constraint, it requires every trajectory to use the
same geometric budget, without assuming that an optimum
constrained by inequality would saturate it.

\subsection{Channel-dependent trajectory optimization}

The integrated local QFI measures sensitivity to the
encoded parameter $u$. Under a fixed input state QFI
path length, it also depends on the distribution of
sensitivity along the trajectory. Defining
\begin{equation}
s_0(u)=
\sqrt{\dot q(u)^{\mathsf T}F_{Q,0}(q(u))\dot q(u)},
\end{equation}
we obtain
\begin{equation}
J_{\mathrm{local}}^0[q]
=
L_{\mathrm{ref}}^2+
\int_0^1
\left(s_0(u)-L_{\mathrm{ref}}\right)^2\,du.
\end{equation}
Thus, at fixed geometric length, integrated input state
QFI favors nonuniform sensitivity with respect to $u$.
The channel-output integrated QFI likewise depends
on both the trajectory and its parameterization.
We use integrated QFI as a measure of average local
sensitivity to the encoded parameter, rather than
as a direct measure of estimation error.

We combine normalized local and global
distinguishability objectives as
\begin{equation}
J_{\mathcal E}[q]
=
\frac12
\frac{J_{\mathrm{local}}^{\mathcal E}[q]}
{R_{\mathrm{local}}}
+
\frac12
\frac{J_{\mathrm{global}}^{\mathcal E}[q]}
{R_{\mathrm{global}}},
\label{eq:combined_objective}
\end{equation}
with fixed normalization constants
\begin{equation}
\begin{aligned}
R_{\mathrm{local}} &= 22.60060619,\\
R_{\mathrm{global}} &= 0.04188747.
\end{aligned}
\end{equation}
The normalization constants are obtained from a separate fixed noiseless reference trajectory, which is not constrained to the path length $L_{\mathrm{ref}}$. The local normalization $R_{\rm local}$ is its integrated input-state QFI, while $R_{\rm global}$ is the minimum eligible pairwise trace distance evaluated on a uniform 25-point parameter grid. The latter is a discrete-grid reference value rather than the continuous minimum defined in \eqref{eq:global_objective}. Both constants are held fixed across all channels and objective weights.

For each channel, we solve
\begin{equation}
\begin{aligned}
\max_{q\in\mathcal Q}\quad
&J_{\mathcal E}[q]\\
\text{subject to}\quad
&L_0[q]=L_{\mathrm{ref}},
\end{aligned}
\label{eq:optimization_problem}
\end{equation}
where $\mathcal Q$ is the admissible parameterized
trajectory family.
We compare channel specific trajectories with the
reference optimized at $\lambda=0$ and with trajectories
optimized for other channels. Because the optimization
is nonconvex and restricted to a finite-dimensional
trajectory family, the solutions are numerical rather
than certified global optima.
The formulation is kinematic, where $u$ represents encoded
information, not physical evolution time. The objectives characterize
local quantum statistical sensitivity and global
state distinguishability.

\section{Numerical Methodology}
\label{sec:methodology}

We specify the trajectory parameterization, channel calibration,
and numerical optimization procedure used in the investigation.
The trajectories are represented by an $11$-parameter family and
optimized under a common input state QFI path length constraint.
For each calibrated channel, the optimization combines integrated
local QFI with the minimum output state trace distance over
continuous parameter pairs separated by at least $\delta=0.1$.

\subsection{Trajectory parameterization}

We represent each encoding trajectory using the four qutrit
coordinates introduced in Section~\ref{sec:problem},
\begin{equation}
q(u)=
\bigl(\alpha(u),\beta(u),\theta_1(u),\theta_2(u)\bigr)^{\mathsf T},
\qquad 0\leq u\leq1.
\end{equation}
The corresponding pure qutrit state is defined in
\eqref{eq:qutrit}.
The numerical optimization is restricted to the
$11$-parameter trajectory family
\begin{align}
\alpha(u)
&=\alpha_0+A_\alpha\sin(2\pi u+\phi_\alpha),\\
\beta(u)
&=\beta_0+A_\beta\sin(2\pi u+\phi_\beta),\\
\theta_1(u)
&=a_1u+b_1\sin(2\pi u),\\
\theta_2(u)
&=a_2u+b_2\sin(2\pi u+\phi_\theta).
\end{align}
The ordered parameter vector is
\begin{equation}
\boldsymbol{c}=
\bigl(
\alpha_0,\beta_0,A_\alpha,A_\beta,
\phi_\alpha,\phi_\beta,
a_1,a_2,b_1,b_2,\phi_\theta
\bigr)^{\mathsf T}.
\end{equation}
The coefficient bounds are
\begin{align}
0.50&\leq\alpha_0,\beta_0\leq1.07,
&
0&\leq A_\alpha,A_\beta\leq0.35,
\\
-\pi&\leq\phi_\alpha,\phi_\beta,\phi_\theta\leq\pi,
&
\frac{\pi}{2}&\leq a_1,a_2\leq\frac{3\pi}{2},
\\
-\frac{\pi}{2}&\leq b_1,b_2\leq\frac{\pi}{2}.
\end{align}
These bounds ensure
\begin{equation}
0.15\leq\alpha(u),\beta(u)\leq1.42
\end{equation}
for all $u\in[0,1]$, keeping the population coordinates
away from their singular boundaries. No pointwise clipping
or coordinate normalization is applied. The coefficient bounds restrict the trajectory family considered in the numerical optimization. For the trajectory optimized at $\lambda=0.9$, five coefficients reach their prescribed bounds: $\alpha_0$, $A_\alpha$, $A_\beta$, $b_1$, and $b_2$. The coefficients $a_1$ and $a_2$ are close to their upper bounds but remain strictly interior. Hence, the reported performance comparisons are specific to the prescribed parameter ranges.

The trajectory tangent is evaluated analytically:
\begin{equation}
\dot q(u)=
\begin{pmatrix}
2\pi A_\alpha\cos(2\pi u+\phi_\alpha)\\
2\pi A_\beta\cos(2\pi u+\phi_\beta)\\
a_1+2\pi b_1\cos(2\pi u)\\
a_2+2\pi b_2\cos(2\pi u+\phi_\theta)
\end{pmatrix}.
\end{equation}
This tangent determines the local QFI density in
\eqref{eq:local_qfi_objective} and the input state QFI path length
constraint in \eqref{eq:clean_length}. The phase coordinates
are kept as real-valued functions, with their physical
periodicity represented through the factors
$e^{-i\theta_1}$ and $e^{-i\theta_2}$ in \eqref{eq:qutrit}.
Thus, the optimization searches a prescribed finite-dimensional
family of continuous trajectories rather than arbitrary curves
on $\mathbb{CP}^2$.

\subsection{Channel calibration}

We consider the channel family in \eqref{eq:channel_family}, with $\eta=0.5$. The mixing parameter $\lambda$ controls the relative contributions of depolarizing and dephasing noise. For each value of $\lambda$, we calibrate the depolarizing parameter $p(\lambda)$ to obtain the same mean directional QFI ratio over a fixed reference ensemble.

The reference ensemble contains $N_s=48$ pure qutrit states
within the admissible coordinate domain and $N_d=32$
tangent directions per state, giving $N=N_sN_d=1536$ combinations. Each tangent direction is normalized using the input state QFI metric.
For a reference state $q$ and a normalized tangent direction $v$, we define the directional QFI ratio as
\begin{equation}
r_{\mathcal E}(q,v)
=
\frac{
v^{\mathsf T}F_{Q,\mathcal E}(q)v
}{
v^{\mathsf T}F_{Q,0}(q)v
}.
\label{eq:directional_qfi_ratio}
\end{equation}

We select $p(\lambda)$ so that the ensemble average equals a common target $r^\star$,
\begin{equation}
\frac{1}{N}
\sum_{m=1}^{N}
r_{\mathcal E_{\lambda,p(\lambda)}}(q_m,v_m)
=
r^\star,
\label{eq:channel_calibration}
\end{equation}
where $r^\star=0.68908231$ corresponds to the directional QFI ratio of the reference depolarizing
channel at $p(0)=0.19770982$.  The numerical investigation uses
\begin{equation}
\lambda\in
\{0,0.1,0.2,0.25,0.3,0.4,0.5,
0.6,0.7,0.75,0.8,0.9\}.
\end{equation}
The corresponding calibrated depolarizing probabilities $p(\lambda)$ are reported in Table~\ref{tab:berg-reference-ensemble-calibration}. The calibration matches the average directional QFI ratio over the reference ensemble. It does not require the channels to have identical QFI metrics or trace distances for individual states. Hence, we can examine how different degrees of anisotropy affect the encoding trajectories while maintaining the same reference measure of average local information loss.

To quantify channel-induced QFI anisotropy, we use the
generalized eigenvalues $\mu_k(q;\lambda)$ defined in
\eqref{eq:qfi_generalized}. The spectral anisotropy statistic is
\begin{equation}
A_{\mathrm{spec}}(\lambda)
=
\frac{1}{N_a}\sum_{s=1}^{N_a}
\frac{
\mu_{\max}(q_s;\lambda)-\mu_{\min}(q_s;\lambda)
}{
\frac14\sum_{k=1}^{4}\mu_k(q_s;\lambda)
},
\label{eq:spectral_anisotropy}
\end{equation}
where $N_a=5$ reference states are used. The statistic measures
the relative spread of the generalized QFI eigenvalues and
vanishes for isotropic QFI contraction. These five states are
distinct from the reference ensemble used for channel calibration.

\begin{table}[htbp]
\centering
\caption{Calibrated depolarizing probabilities for the
channel family
$\mathcal E_\lambda=(1-\lambda)\mathcal D_{p(\lambda)}
+\lambda\mathcal Z_{\eta=0.5}$, where
$\mathcal D_p(\rho)=(1-p)\rho+pI/3$.
The channels are calibrated to a common mean directional
QFI ratio $r^\star=0.68908231$, rounded to eight
decimal places. The maximum absolute deviation from
the full-precision target is $4.0\times10^{-15}$.
At $\lambda=1$, the channel is independent of $p$,
and the reference-ensemble mean is $0.84287261$,
so the calibration target cannot be attained.}
\setlength{\tabcolsep}{38pt}
\label{tab:berg-reference-ensemble-calibration}
\begin{tabular}{cc}
\hline
$\lambda$ & $p(\lambda)$ \\
\hline
0.00 & 0.19770982 \\
0.10 & 0.18255326 \\
0.20 & 0.16999642 \\
0.25 & 0.16501639 \\
0.30 & 0.16107628 \\
0.40 & 0.15686156 \\
0.50 & 0.15869792 \\
0.60 & 0.16909141 \\
0.70 & 0.19420002 \\
0.75 & 0.21706149 \\
0.80 & 0.25327835 \\
0.90 & 0.44409286 \\
1.00 & --- \\
\hline
\end{tabular}
\end{table}
\subsection{Trajectory optimization}

For each calibrated channel, we optimize the $11$ trajectory parameters using the objective in \eqref{eq:combined_objective}, subject to the equality constraint in \eqref{eq:length_constraint}. 
The reference path length is fixed at the value specified in Section~\ref{sec:problem} for all channels.

We first perform a global numerical search using differential evolution (DE)~\cite{Storn1997}. The SciPy implementation uses a population multiplier of $16$ in an $11$-dimensional parameter space, corresponding to $176$ candidate solutions per generation. We use four fixed random seeds and $100$ generations.

The candidate solutions are subsequently refined using sequential least squares programming (SLSQP)~\cite{Kraft1988} with the geometric constraint imposed explicitly. We also perform local refinements initialized from Sobol sequences at selected channel settings to examine convergence from additional starting points. The optimization problem is nonconvex. We therefore report the resulting trajectories as numerically optimized solutions within the prescribed $11$-parameter family, without claiming global optimality.

\subsection{Numerical evaluation}

We evaluate global distinguishability by minimizing the output state trace distance over continuous parameter pairs satisfying $0\leq u<v\leq 1$ and $v-u\geq\delta$, with $\delta=0.1$. For each candidate trajectory, we identify the minimum distance pair using a coarse parameter search followed by multistart local minimization, including the boundary $v=u+\delta$ and the parameter domain boundaries.

The outer optimization maximizes the combined normalized local and global objectives in \eqref{eq:combined_objective}, subject to the prescribed path length. The inner minimization determines the global distinguishability objective in \eqref{eq:global_objective} for each candidate trajectory. We compare trajectories optimized for individual channels with the reference trajectory optimized at $\lambda=0$, evaluated under the same channel conditions. Additional comparisons evaluate trajectories under channels different from those used during optimization.

We examine the generalized QFI eigenvalues in \eqref{eq:qfi_generalized} to characterize the directional properties of each channel. Numerical checks include verification of the calibrated mean directional QFI ratio, the prescribed path length, and the optimized objective values. The minimum trace distances are independently checked using finer parameter grids.

For each calibrated channel, four independent DE/SLSQP runs were performed, together with two
warm-start refinements. All $48$ independent runs satisfied the relative path length tolerance of
$10^{-5}$ under both the original $25$-point quadrature and independently converged integration,
and $46$ reported successful SLSQP termination. The largest absolute path length residual was
$1.47\times10^{-6}$ under the original quadrature, compared with $4.31\times10^{-5}$ under converged
integration. All $24$ warm start refinements and $12$ selected principal trajectories also satisfied
the continuous length tolerance. For the selected trajectories, independent verification on a
1601-point grid gave minimum trace distances differing from the continuous minima by at most
$1.49\times10^{-5}$. These checks support numerical feasibility and consistency without establishing
global optimality. The optimization robustness results are summarized in Table~\ref{tab:optimization_robustness}.
Table~\ref{tab:optimization_robustness} includes only the four independent DE/SLSQP runs per channel. The principal trajectories are selected from the larger candidate set, which also includes the warm-start refinements.

\begin{table}[h]
\centering
\begin{threeparttable}
\caption{Numerical robustness across four independent DE/SLSQP
runs per calibrated channel. Best, median, and worst denote
the verified combined objective.}
\label{tab:optimization_robustness}
\setlength{\tabcolsep}{10pt}
\begin{tabular}{ccccc}
\toprule
$\lambda$ & Best & Median & Worst & Feasible\tnote{a} \\
\midrule
0.00 & 5.7061 & 5.6511 & 5.5676 & 4/4 \\
0.10 & 5.6244 & 5.5718 & 5.5156 & 4/4 \\
0.20 & 5.5071 & 5.4501 & 5.4040 & 4/4 \\
0.25 & 5.4342 & 5.3876 & 5.3305 & 4/4 \\
0.30 & 5.3528 & 5.3145 & 5.2553 & 4/4 \\
0.40 & 5.1687 & 5.1368 & 5.0927 & 4/4 \\
0.50 & 4.9749 & 4.9035 & 4.8827 & 4/4 \\
0.60 & 4.7604 & 4.7103 & 4.7010 & 4/4 \\
0.70 & 4.5416 & 4.5108 & 4.4774 & 4/4 \\
0.75 & 4.4275 & 4.4206 & 4.3861 & 4/4 \\
0.80 & 4.3211 & 4.3117 & 4.2720 & 4/4 \\
0.90 & 4.0996 & 4.0937 & 4.0879 & 4/4 \\
\bottomrule
\end{tabular}
\begin{tablenotes}[flushleft]
\footnotesize
\item[a] Feasible denotes runs satisfying the relative path length tolerance of $10^{-5}$, irrespective of optimizer termination status.
\end{tablenotes}
\end{threeparttable}
\end{table}

\section{Numerical Results}
\label{sec:results}

We investigate how channel-induced anisotropy affects
quantum state distinguishability and trajectory design
using $12$ channels calibrated to the same mean directional
QFI ratio. All trajectories satisfy a common input state
QFI path length constraint.

We first characterize the channel-dependent QFI geometry
and compare channel specific trajectories with the
reference optimized at $\lambda=0$. We then examine
local and global distinguishability, including the
limiting state pairs and the tradeoff between the two
optimization objectives. Finally, we evaluate the
trajectories across different channels.

\begin{figure}[b]
    \centering
    \includegraphics[width=\columnwidth]{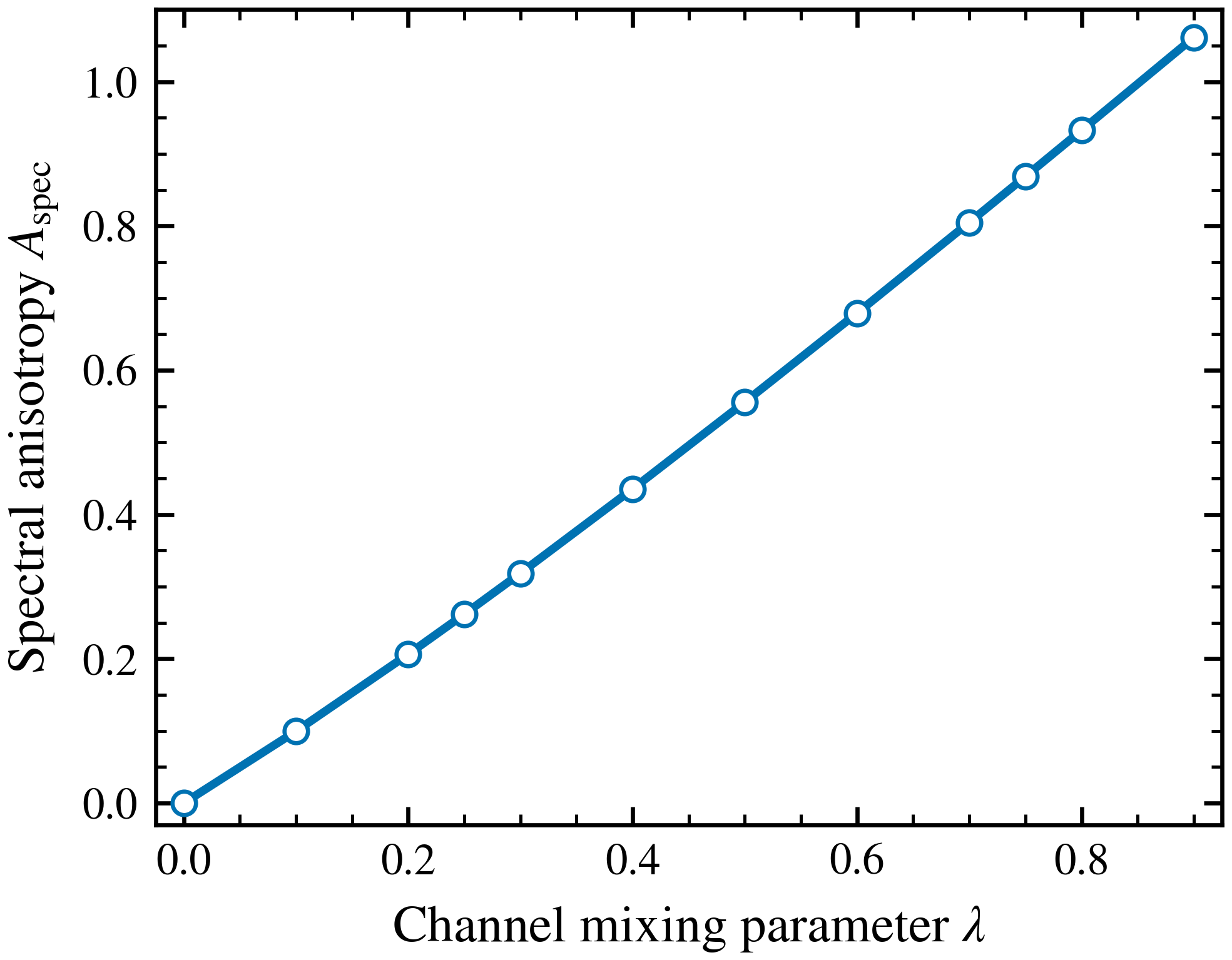}
\vspace{-5mm}
    \caption{Spectral anisotropy of the quantum Fisher information
versus the channel mixing parameter $\lambda$. The depolarizing
parameter is calibrated at each $\lambda$ to maintain a fixed mean
directional QFI ratio over the reference ensemble. Spectral anisotropy,
characterized by the generalized QFI eigenvalues relative to the
input state metric, increases as the dephasing contribution grows.
Thus, channels with matched average local information loss exhibit
different directional QFI properties.}
\label{fig:anisotropy}
\end{figure}

\subsection{Anisotropy of quantum information geometry}

For each $\lambda$, the depolarizing parameter $p(\lambda)$
is calibrated to match the mean directional QFI ratio
$r^\star$ in \eqref{eq:channel_calibration}. Across the
12 channels, the maximum deviation from the full-precision
target is $4.0\times10^{-15}$.

We quantify anisotropy using the spectral statistic
in \eqref{eq:spectral_anisotropy}. At $\lambda=0$, the
channel is purely depolarizing, and the generalized
eigenvalues are equal to numerical precision, giving
an anisotropy statistic of $8.70\times10^{-16}$.
As the dephasing contribution increases, the eigenvalues
become increasingly unequal, and the statistic reaches
$1.061$ at $\lambda=0.9$.

Fig.~\ref{fig:anisotropy} shows this increase in spectral
anisotropy despite the matched mean directional QFI
ratios. Thus, the calibrated channels have comparable
ensemble-average QFI preservation but differ in how
they preserve local distinguishability along tangent
directions.

For two equally likely quantum states, the minimum
binary discrimination error probability is
\begin{equation}
P_e^{\mathrm{opt}}
=
\frac{1-D_{\mathrm{tr}}(\rho,\sigma)}{2}.
\end{equation}
At $\lambda=0.9$, the limiting state pairs yield
optimal binary error probabilities of $0.4144$ and
$0.3785$ for the reference and channel specific
trajectories, respectively. This corresponds to
a reduction of $3.59$ percentage points.

\begin{figure}[b]
    \centering
    \includegraphics[width=\columnwidth]{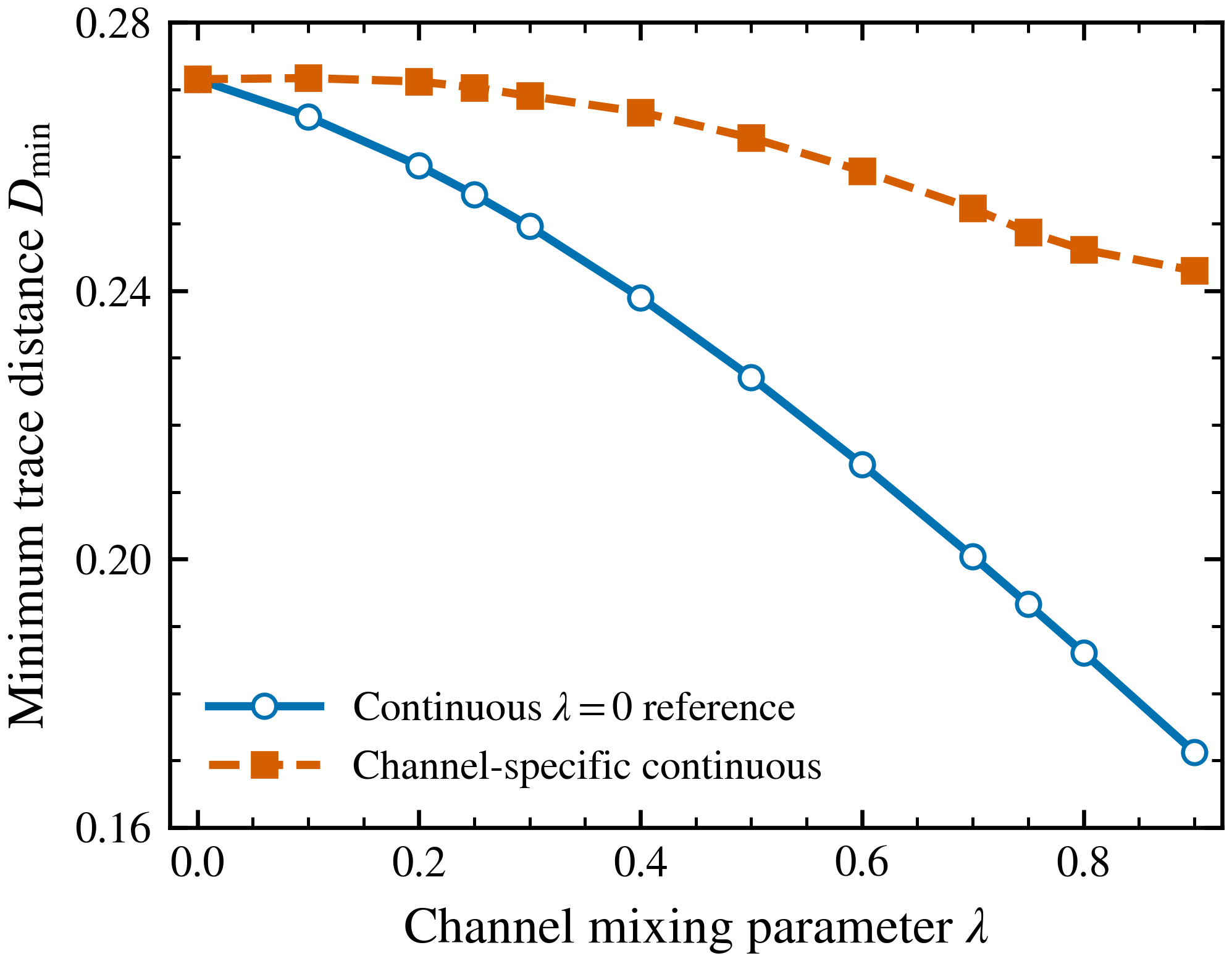}
\vspace{-5mm}
\caption{Minimum trace distance versus the channel mixing parameter
$\lambda$. We compare the unrotated reference trajectory
optimized for the calibrated isotropic channel at $\lambda=0$
with trajectories optimized for the individual calibrated
channels within the original 11-parameter family. Both
trajectories are evaluated under the same channel at each
value of $\lambda$, using the continuous distinguishability
criterion with $\delta=0.1$, matched mean directional QFI
ratios, and a common input state QFI path length constraint.
The advantage of channel specific optimization over the
unrotated reference increases across the investigated
channel family.}
\label{fig:min_trace_dist}
\end{figure}

Fig.~\ref{fig:min_trace_dist} summarizes the results
across the calibrated channel family. The increasing
advantage of channel specific optimization shows that
matched mean directional QFI preservation does not
imply comparable global distinguishability for
a fixed encoding trajectory.

\begin{table}[b]
\centering
\caption{Continuous minimum trace distance with $\delta=0.1$
for the reference trajectory optimized at $\lambda=0$
and the channel specific trajectories optimized within
the prescribed 11-parameter family. All trajectories
are evaluated under the channel specified by $\lambda$
and satisfy the common input state QFI path length
constraint.}
\label{tab:berg_global_results}
\begin{tabular}{cccc}
\toprule
$\lambda$ &
Reference &
For channel &
Difference \\
\midrule
0.00 & 0.271529 & 0.271529 & 0.000000 \\
0.10 & 0.265962 & 0.271700 & 0.005738 \\
0.20 & 0.258648 & 0.271190 & 0.012541 \\
0.25 & 0.254339 & 0.270295 & 0.015956 \\
0.30 & 0.249611 & 0.269031 & 0.019420 \\
0.40 & 0.239003 & 0.266628 & 0.027625 \\
0.50 & 0.227083 & 0.262787 & 0.035704 \\
0.60 & 0.214129 & 0.257873 & 0.043744 \\
0.70 & 0.200384 & 0.252275 & 0.051891 \\
0.75 & 0.193278 & 0.248759 & 0.055481 \\
0.80 & 0.186041 & 0.246128 & 0.060086 \\
0.90 & 0.171240 & 0.242991 & 0.071751 \\
\bottomrule
\end{tabular}
\end{table}
\subsection{Performance of optimized trajectories}

We compare channel specific trajectories with the
reference optimized at $\lambda=0$, evaluating both
under the same channel and the common path length
constraint $L_0[q]=L_{\mathrm{ref}}$.

Table~\ref{tab:berg_global_results} reports the minimum
trace distances for the original 11-parameter trajectory
family. At $\lambda=0$, the trajectories coincide
by construction. The advantage of channel specific
optimization over the unrotated reference increases
with $\lambda$. At $\lambda=0.5$, the minimum trace
distance increases from $0.2271$ to $0.2628$,
while at $\lambda=0.9$ it increases from $0.1712$
to $0.2430$, a relative improvement of $41.9\%$
for $\delta=0.1$.

\begin{figure}[t]
    \centering
    \includegraphics[width=\columnwidth]{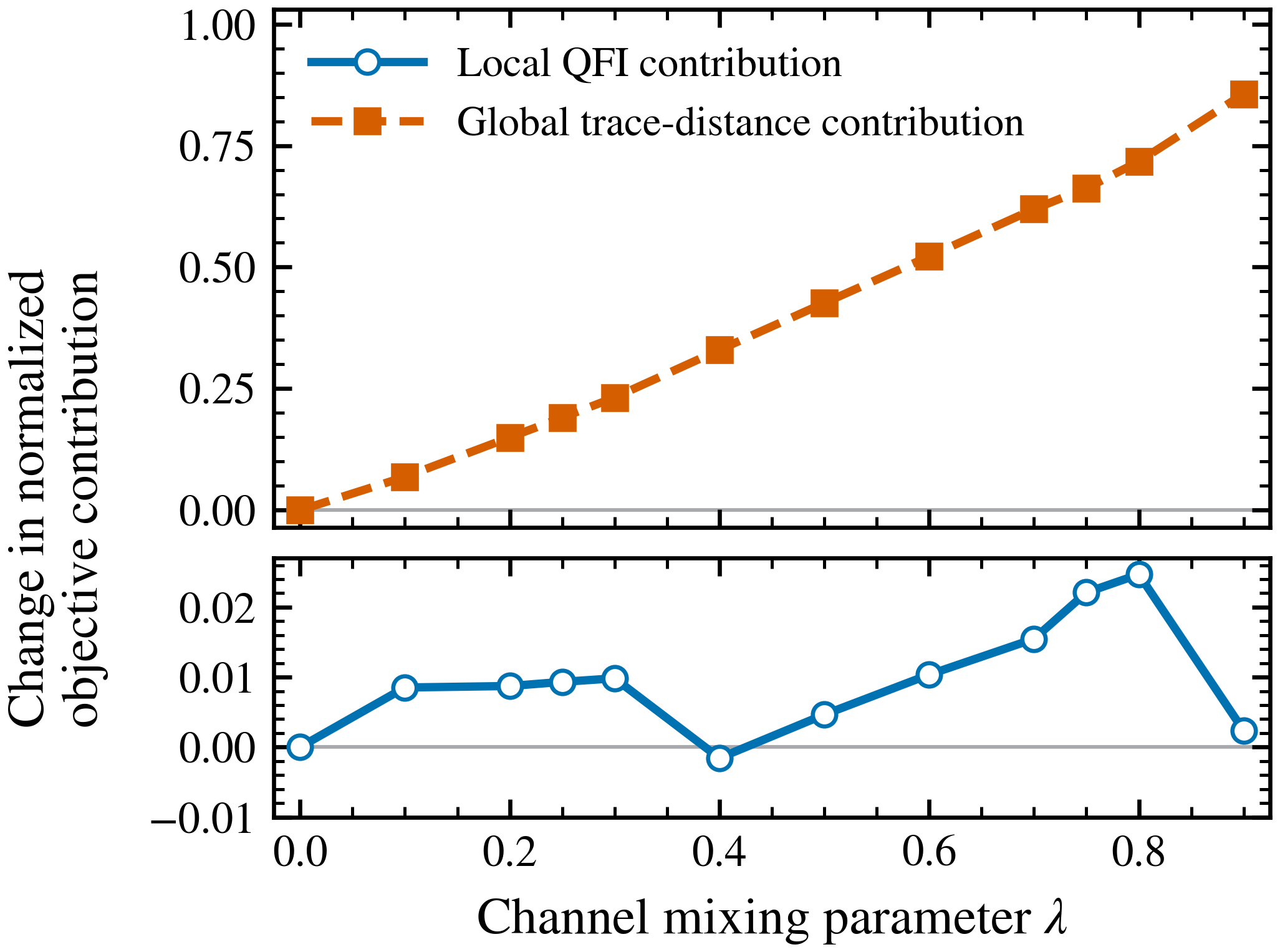}
\vspace{-5mm}
    \caption{Local and global contributions to the improvement in the
combined objective versus the channel mixing parameter $\lambda$.
The plotted quantities are the differences in the weighted, normalized
local QFI and global trace-distance contributions between trajectories
optimized for each calibrated channel and the reference trajectory
optimized at $\lambda=0$. Both trajectories are evaluated under the
same channel. The improvement is dominated by global distinguishability, while the local QFI contribution
is comparatively small and can be negative.}
\label{fig:local_and_global}
\end{figure}
\begin{figure*}[t]
    \centering
    \subfloat[\label{fig:berg4a}]
    {\includegraphics[width=0.33\textwidth]{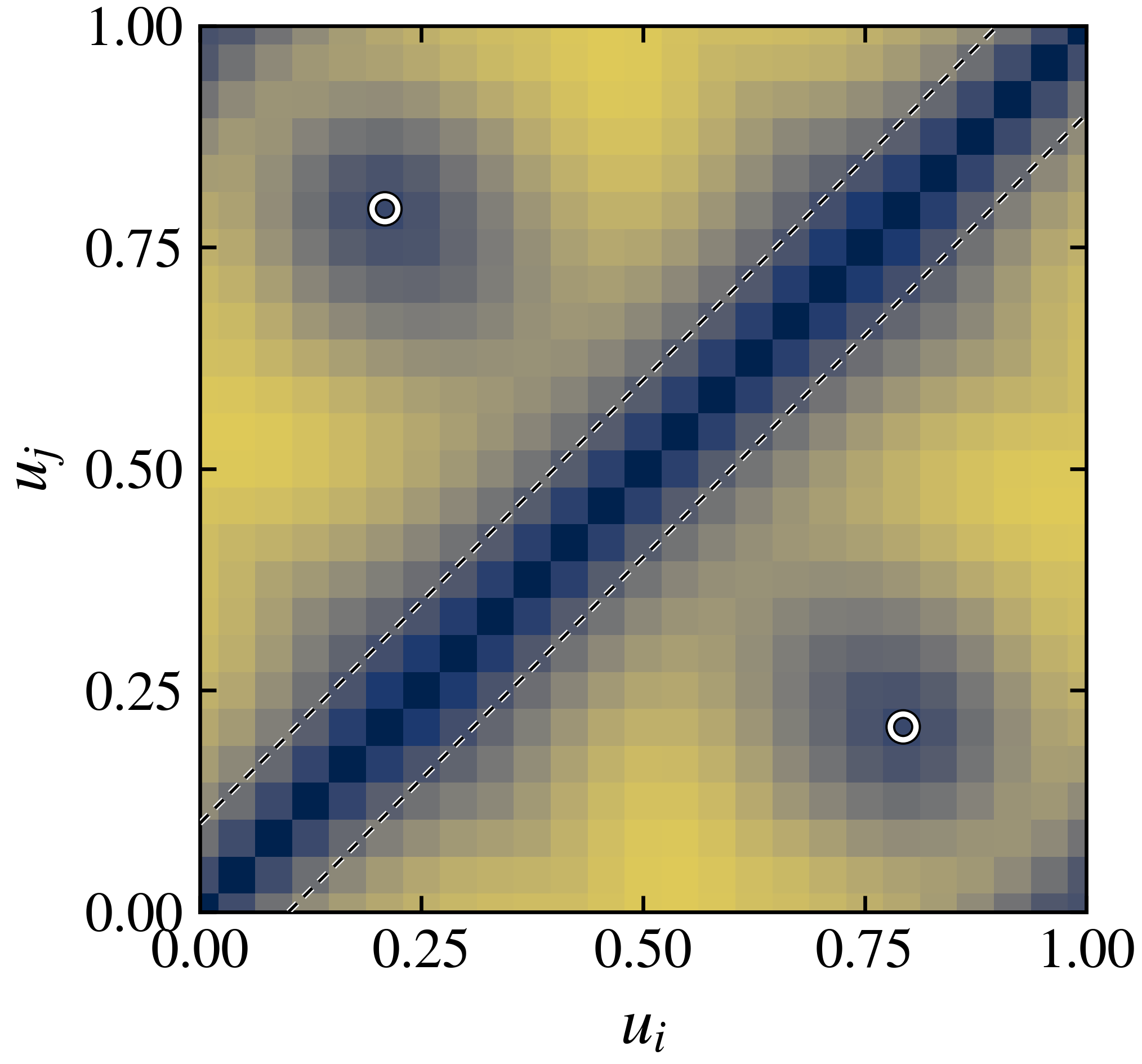}}
    \hfil
    \subfloat[\label{fig:berg4b}]
    {\includegraphics[width=0.33\textwidth]{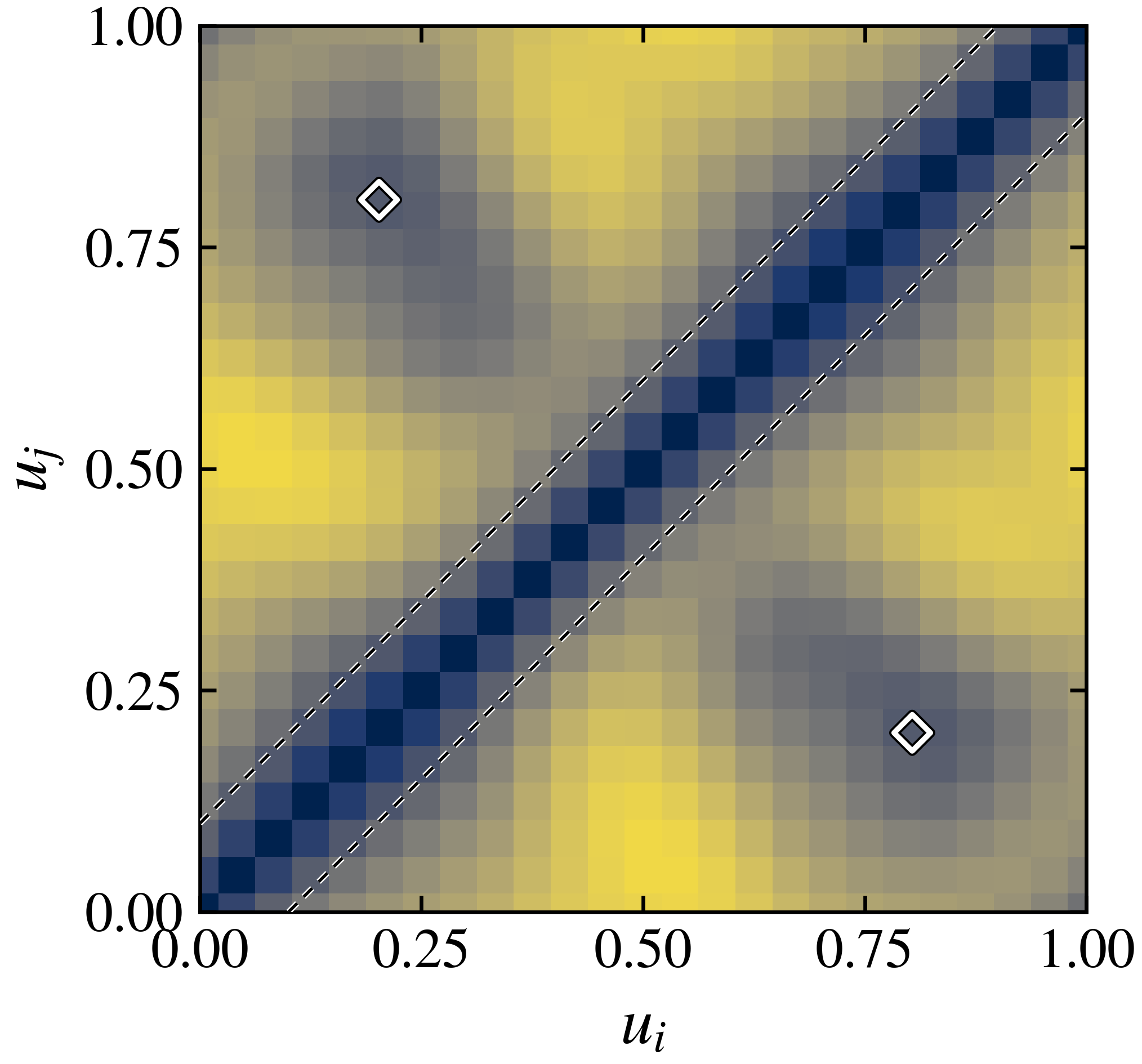}}
    \hfil
    \subfloat[\label{fig:berg4c}]
    {\includegraphics[width=0.33\textwidth]{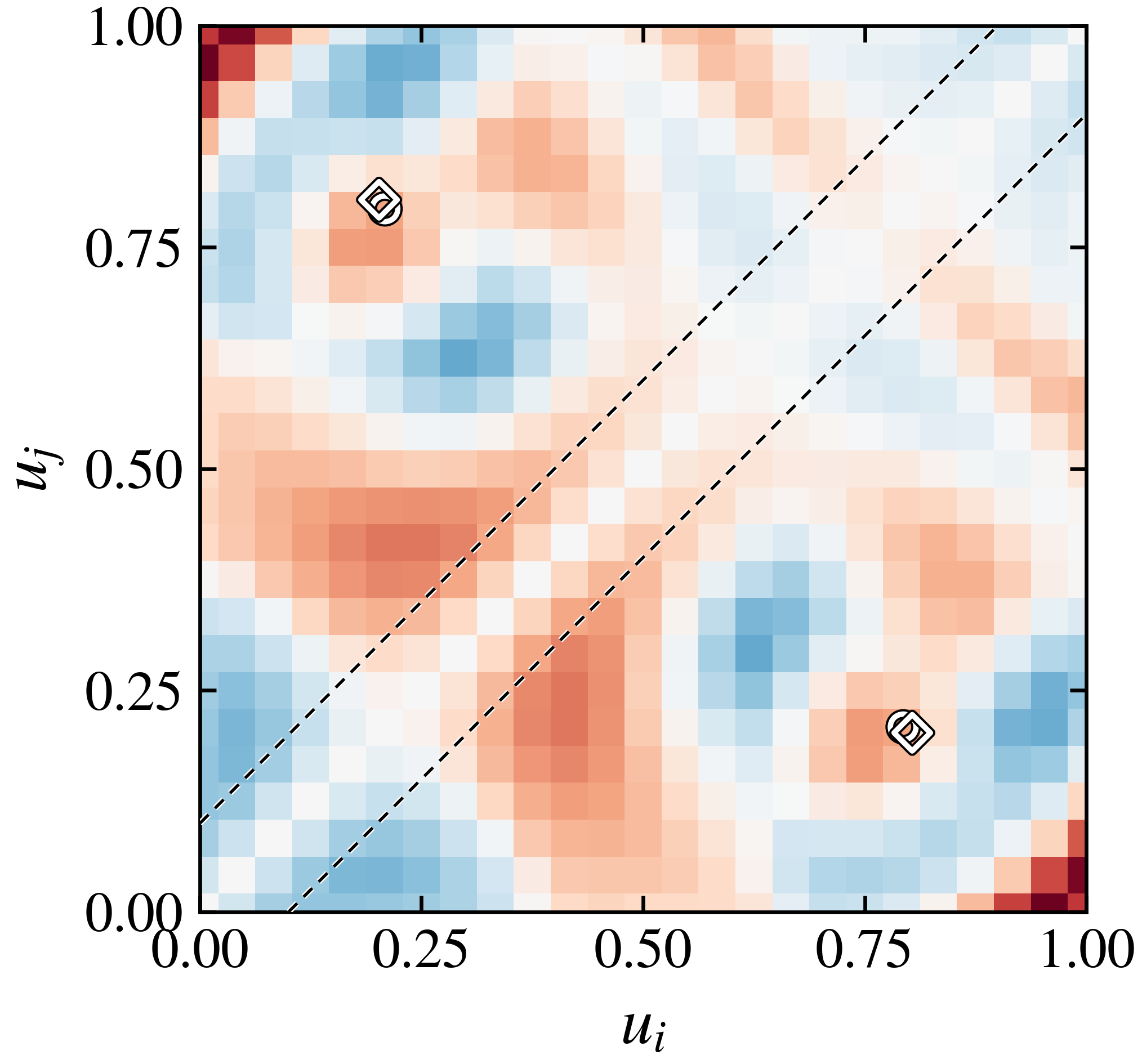}}

    \par\smallskip

    \makebox[0.64\textwidth][c]{%
        \includegraphics[width=0.55\textwidth]{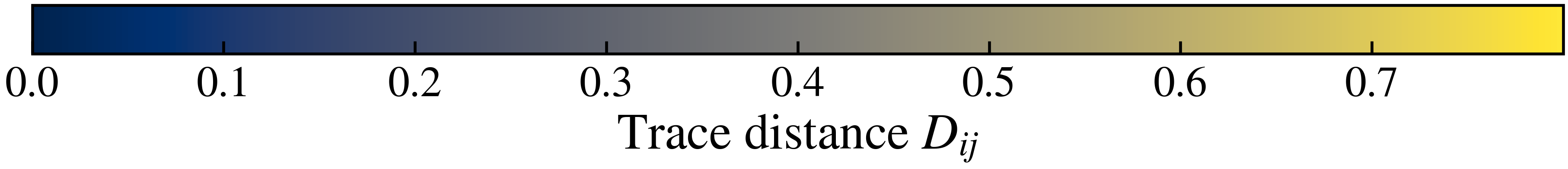}%
    }%
    \hfill
    \makebox[0.31\textwidth][c]{%
        \includegraphics[width=0.28\textwidth]{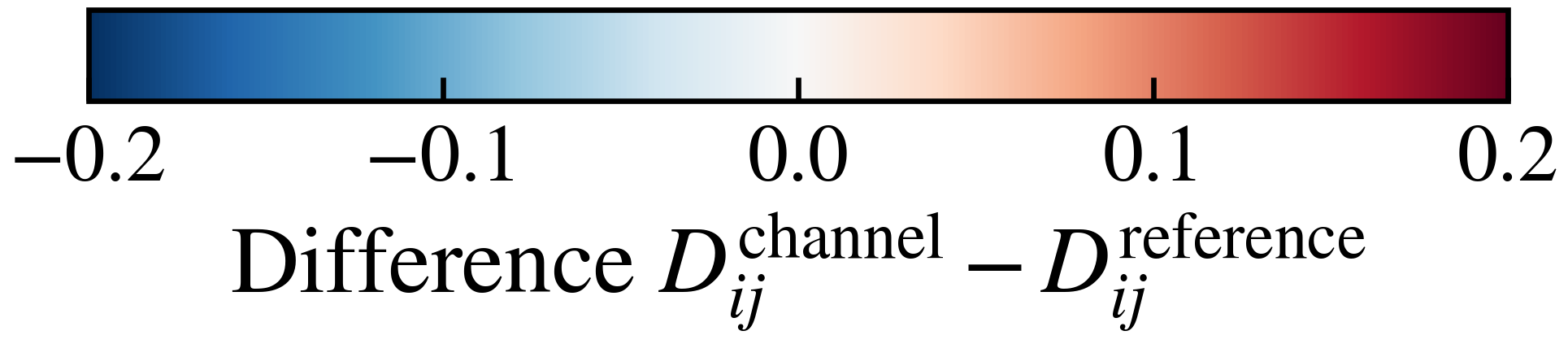}%
    }
\caption{Pairwise trace distances between encoded quantum
states evaluated under the calibrated channel at
$\lambda=0.9$. (a) Reference trajectory optimized at
$\lambda=0$. (b) Channel specific trajectory optimized at
$\lambda=0.9$. (c) Difference between (b) and (a).
Both trajectories satisfy the same input-state QFI path
length constraint. Circles and diamonds mark the limiting
pairs of the reference and channel specific trajectories,
near $(u_i,u_j)=(0.209,0.793)$ and $(0.202,0.804)$,
respectively. Both marker types appear in (c), where
they nearly coincide. Each pair appears twice due to
matrix symmetry. Dashed lines indicate the boundaries
$|u_i-u_j|=\delta=0.1$ of the excluded diagonal band.
Channel specific optimization increases the minimum
trace distance. At $\delta=0.1$, long range self approach
determines the minimum, although a competing short-range
boundary pair has a trace distance only
$1.46\times10^{-5}$ larger.}
    \label{fig:pairwise}
\end{figure*}

\subsection{Local versus global distinguishability}

We decompose the improvement in the combined objective
into its weighted, normalized local QFI and global
trace-distance contributions. Fig.~\ref{fig:local_and_global}
shows that, within the original 11-parameter trajectory
family, the improvement over the unrotated reference is
dominated by global distinguishability across the 12
calibrated channels. The local contribution is comparatively
small and can be negative, as observed at $\lambda=0.4$.
Thus, an increase in the combined objective does not
require an increase in integrated local QFI.

To examine the underlying state separations, we identify
the continuous parameter pairs attaining the minimum
output state trace distance under $v-u\geq\delta=0.1$.
At $\lambda=0.9$, the reference trajectory has its
limiting pair at
\begin{equation}
(u,v)=(0.2088,0.7935),
\label{eq:limiting_pair}
\end{equation}
with minimum trace distance $0.1712$. For the
channel specific trajectory, the limiting pair is
$(u,v)=(0.2021,0.8037)$, with minimum trace
distance $0.2430$.

Fig.~\ref{fig:pairwise} compares the pairwise
trace-distance matrices under the same calibrated
channel. Channel specific optimization increases
the minimum trace distance by $41.9\%$, although
both limiting pairs remain well separated in the
information parameter. The improvement therefore
reduces the effect of long-range self-approach
rather than eliminating it.

\subsection{Fixed Unitary Orientation Baseline}
\label{sec:fixed_unitary}

To isolate the effect of trajectory orientation, we consider
a fixed unitary transformation of the reference trajectory,
\begin{equation}
\rho_U(u)=U\rho_{\rm ref}(u)U^\dagger,
\qquad U\in SU(3).
\end{equation}
The unitary is parameterized using the eight Gell-Mann
generators and optimized under the calibrated $\lambda=0.9$
channel. Since the same unitary is applied at every parameter
value, input-state QFI length and pairwise input-state trace
distances are preserved. Any change in output information
measures therefore arises from the orientation relative to
the anisotropic channel.

Table~\ref{tab:fixed_unitary} compares the unrotated
reference, two fixed unitary candidates, and the previously
optimized channel specific trajectory. The orientation search
maximizes the combined objective. The two reported rotation
candidates achieve the largest combined objective and the
largest minimum trace distance, respectively, among the five
evaluated candidates. Further optimization details, candidate results, and
numerical validation are provided in
Sec.~\ref{sec:supp_fixed_unitary}.

\begin{table}[b]
\centering
\caption{Fixed unitary orientation comparison under the calibrated
$\lambda=0.9$ channel with $\delta=0.1$. All trajectories satisfy
the common input-state QFI length constraint within the prescribed
tolerance. The two SU(3) rotations are selected by the largest
combined objective and minimum trace distance among five optimized
candidates. Integrated QFI values use converged quadrature.}
\label{tab:fixed_unitary}
\begingroup
\small
\setlength{\tabcolsep}{5pt}
\begin{tabular}{lccc}
\toprule
Trajectory & $J_{\rm local}^{\mathcal E}$ & $D_{\min}$ & $J$ \\
\midrule
Reference               & 54.596034  & 0.171240 & 3.251891 \\
SU(3), max $J$           & 113.328714 & 0.239499 & \textbf{5.366042} \\
SU(3), max $D_{\min}$    & 109.288733 & \textbf{0.244988} & 5.342190 \\
channel specific        & 54.702507  & 0.242991 & 4.110718 \\
\bottomrule
\end{tabular}
\endgroup
\end{table}

The best fixed unitary rotation increases the combined
objective from $3.2519$ to $5.3660$ relative to the
unrotated reference. Its objective also exceeds that of the
channel specific trajectory by approximately $30.5\%$.
A second rotation achieves a minimum trace distance of
$0.2450$, slightly exceeding the channel specific value
of $0.2430$.

Under the depolarizing channel at $\lambda=0$, all fixed unitary rotations of the reference trajectory achieve the same objective as the unrotated reference. Under the anisotropic channel at $\lambda=0.9$, the selected rotations outperform the channel specific trajectory in the combined objective. Hence, orientation relative to the channel affects output information measures without changing the intrinsic input state geometry. Since the fixed unitary orbit extends beyond the original 11-parameter trajectory family, these results do not contradict the earlier within-family optimization.

\begin{figure*}[t]
\centering
\includegraphics[width=\textwidth]{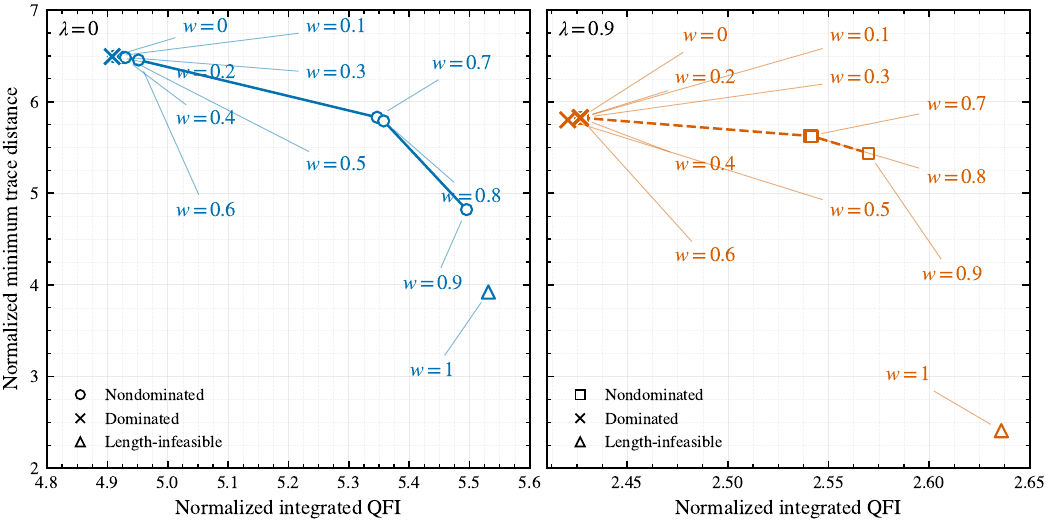}
\caption{Local and global distinguishability for trajectories
optimized with different objective weights $w$.
The left and right panels correspond to $\lambda=0$
and $\lambda=0.9$, respectively, with a common vertical
scale and separate horizontal scales.
Circles and squares indicate feasible nondominated
solutions, while crosses indicate dominated solutions.
Lines connect the sampled feasible nondominated points.
The two $w=1$ endpoints, marked by triangles, fail the
continuous length feasibility tolerance and are excluded
from the Pareto comparison.}
\label{fig:pareto}
\end{figure*}

\subsection{Local and global objective tradeoff}

To examine the tradeoff between local and global distinguishability, we generalize
\eqref{eq:combined_objective} to
\begin{equation}
J_{\mathcal E}^{(w)}[q]
=
w\frac{J_{\mathrm{local}}^{\mathcal E}[q]}{R_{\mathrm{local}}}
+
(1-w)\frac{J_{\mathrm{global}}^{\mathcal E}[q]}{R_{\mathrm{global}}},
\label{eq:weighted_objective}
\end{equation}
where $0\leq w\leq1$. The endpoints $w=0$ and $w=1$
correspond to global-only and local-only optimization,
respectively, while $w=0.5$ recovers the original objective.

Fig.~\ref{fig:pareto} shows the normalized local and global
objectives for trajectories optimized with different
weights under the common path length constraint.
At $\lambda=0$, increasing the emphasis on local QFI
generally reduces global distinguishability, revealing
a pronounced tradeoff. At $\lambda=0.9$, the sampled
trajectories occupy a narrower range of integrated QFI,
while their minimum trace distances vary substantially,
particularly near $w=1$.

Independent continuous length verification shows that
the two $w=1$ solutions exceed the prescribed relative
path length tolerance of $10^{-5}$, with relative
residuals of $1.89\times10^{-5}$ at $\lambda=0$
and $6.95\times10^{-5}$ at $\lambda=0.9$.
These points are shown for completeness but excluded
from the feasible Pareto comparison.

Several solutions are dominated by trajectories obtained
at other weights, consistent with the nonconvexity of
the optimization problem and incomplete convergence to
the best attainable tradeoffs. The nondominated points
represent the best solutions within the numerical sample,
not a certified Pareto frontier. These results show that
improving local sensitivity does not necessarily preserve
global state separation.

\begin{table}[b!]
\centering
\caption{Performance of continuously optimized trajectories under
different calibrated channels. Rows indicate the evaluation channel,
and columns indicate the channel used for trajectory optimization.
Minimum trace distances are evaluated continuously with $\delta=0.1$.
Both trajectories satisfy the same input state QFI path length constraint.}
\label{tab:berg_cross_channel}
\setlength{\tabcolsep}{14pt}
\begin{tabular}{lcc}
\toprule
& $\lambda=0$ & $\lambda=0.9$ \\
\midrule
\multicolumn{3}{c}{Minimum trace distance} \\
\midrule
Evaluated at $\lambda=0$
& 0.271529 & 0.227800 \\
Evaluated at $\lambda=0.9$
& 0.171240 & 0.242991 \\
\midrule
\multicolumn{3}{c}{Combined objective $J_{\mathcal E}$} \\
\midrule
Evaluated at $\lambda=0$
& 5.706128 & 5.132535 \\
Evaluated at $\lambda=0.9$
& 3.251891 & 4.110718 \\
\bottomrule
\end{tabular}
\end{table}

\subsection{Performance under different channels}

We examine cross-channel performance by comparing
trajectories optimized for the isotropic channel at
$\lambda=0$ and the anisotropic channel at $\lambda=0.9$.
Table~\ref{tab:berg_cross_channel} reports their minimum
trace distances and combined objectives, with rows
indicating evaluation channels and columns indicating
optimization channels.

Under isotropic noise, the trajectory optimized at
$\lambda=0$ achieves a minimum trace distance of
$0.2715$, compared with $0.2278$ for the trajectory
optimized at $\lambda=0.9$. Under anisotropic noise,
the ordering reverses, with corresponding values of
$0.1712$ and $0.2430$.
The combined objective follows the same pattern.
Under isotropic noise, the respective values are
$5.7061$ and $5.1325$, while under anisotropic
noise they are $3.2519$ and $4.1107$.

Neither of the two trajectories in
Table~\ref{tab:berg_cross_channel} performs best
under both channels. Each achieves a higher minimum
trace distance and a larger combined objective
under its optimization channel. However, the
depolarizing channel is invariant under fixed
unitary rotations. The rotated reference trajectories
considered in Sec.~\ref{sec:fixed_unitary} therefore
achieve the same objective as the unrotated reference
at $\lambda=0$, while outperforming both original
trajectories in the combined objective at
$\lambda=0.9$. Hence, the observed ranking reversal
applies to the two trajectories in the original
11-parameter family and does not establish a
general ranking reversal when additional unitary
orientations are allowed.

\section{Theoretical Analysis}
\label{sec:theory}

The numerical results show that trajectories optimized for different
quantum channels can exhibit substantial differences in global
distinguishability, even when the channels have matched mean directional
QFI ratios over the reference ensemble. 
Within the original $11$-parameter trajectory family,
the combined objective improvement is dominated by
increased minimum trace distance. The fixed unitary
orientation comparison additionally reveals a
substantial local-QFI contribution to the improvement
over the unrotated reference.
We now examine the mathematical relationship between local QFI
geometry and global state distinguishability. We first use
established relations between the Bures angle, QFI path length,
and trace distance to bound state separation. We then derive
distinguishability bounds for the investigated quantum channels.
We subsequently characterize the contraction of the QFI metric
and examine how the channel affects the relative performance
of the investigated trajectories.

\subsection{Relationship between local QFI and global distinguishability}
\label{sec:theory_local_global}

Local QFI characterizes the distinguishability of quantum
states under infinitesimal changes in the information
parameter. For finite parameter differences, trace
distance depends only on the endpoint states, while
the QFI accumulated along a connecting trajectory
provides an upper bound on their distinguishability.

For a quantum channel $\mathcal E$, consider two information parameters $u_a<u_b$. The QFI path length between the corresponding output states is
\begin{equation}
L_{\mathcal E}(u_a,u_b)
=
\int_{u_a}^{u_b}
\sqrt{
\dot q(u)^{\mathsf T}
F_{Q,\mathcal E}(q(u))
\dot q(u)
}\,du.
\label{eq:channel_path_length}
\end{equation}

Let $F(\rho,\sigma)$ denote the squared Uhlmann fidelity~\cite{Uhlmann1976,Jozsa1994}, and define the Bures angle~\cite{Bures1969} as
\begin{equation}
A_{\mathrm B}(\rho,\sigma)
=
\arccos\sqrt{F(\rho,\sigma)}.
\label{eq:bures_angle}
\end{equation}

The Bures angle is the geodesic distance associated with the
QFI metric, with the conventional factor of $1/4$ in the metric
tensor \cite{Wootters1981,Braunstein1994,Bengtsson2017}.
Consequently, the distance between two states cannot exceed
the length of a path connecting them~\cite{Anandan1990,Deffner2017}:
\begin{equation}
A_{\mathrm B}
\left(
\rho_{\mathcal E}(u_a),
\rho_{\mathcal E}(u_b)
\right)
\leq
\frac12 L_{\mathcal E}(u_a,u_b).
\label{eq:bures_length_bound}
\end{equation}

The fidelity and trace distance satisfy the
Fuchs--van de Graaf inequality \cite{Fuchs1999}
\begin{equation}
D_{\mathrm{tr}}(\rho,\sigma)
\leq
\sqrt{1-F(\rho,\sigma)}
=
\sin A_{\mathrm B}(\rho,\sigma).
\label{eq:fidelity_trace_bound}
\end{equation}

Combining \eqref{eq:bures_length_bound} and \eqref{eq:fidelity_trace_bound} gives
\begin{equation}
\boxed{
D_{\mathrm{tr}}
\left(
\rho_{\mathcal E}(u_a),
\rho_{\mathcal E}(u_b)
\right)
\leq
\sin\left(
\min\left\{
\frac12 L_{\mathcal E}(u_a,u_b),
\frac{\pi}{2}
\right\}
\right).
}
\label{eq:qfi_trace_bound}
\end{equation}

Equation~\eqref{eq:qfi_trace_bound} establishes an upper bound on global distinguishability in terms of the QFI accumulated along the trajectory. However, it does not provide a lower bound on trace distance. Two states can be close in quantum state space even when the trajectory connecting them has a large QFI path length. This distinction is important for the encoding problem considered here. Increasing local QFI does not necessarily increase the minimum trace distance between states corresponding to widely separated information values. Consequently, optimization of the integrated local QFI objective alone does not guarantee good global distinguishability. The numerical results in Section~\ref{sec:results} illustrate this distinction. Within the original 11-parameter trajectory family, channel specific optimization improves the minimum trace distance primarily by increasing the separation between states associated with widely separated information parameters, while integrated local QFI changes comparatively little.

\subsection{Bounds on global distinguishability under quantum noise}
\label{sec:theory_global_bounds}

We now derive bounds on global distinguishability for the family of depolarizing and dephasing channels considered in this work. Every completely positive, trace-preserving map contracts the trace distance~\cite{Ruskai1994}. The following bounds quantify this contraction for the investigated channel family by relating the trace distance between two states before the channel to their trace distance after the channel.
The channel in \eqref{eq:channel_family} can be written as
\begin{equation}
\mathcal E_{\lambda,p}(\rho)
=
a\rho+b\operatorname{diag}(\rho)+c\frac{I_3}{3},
\label{eq:channel_decomposition}
\end{equation}
where
\begin{equation}
\begin{aligned}
a&=(1-\lambda)(1-p)+\lambda\eta,\\
b&=\lambda(1-\eta),\\
c&=(1-\lambda)p.
\end{aligned}
\label{eq:channel_coefficients}
\end{equation}
For the numerical experiments, we use $\eta=0.5$.

\begin{proposition}
\label{prop:trace_bounds}
Let $\rho$ and $\sigma$ be two pure qutrit states. For $0\leq\lambda,p,\eta\leq1$, the channel in \eqref{eq:channel_decomposition} satisfies
\begin{equation}
aD_{\mathrm{tr}}(\rho,\sigma)
\leq
D_{\mathrm{tr}}\left(
\mathcal E_{\lambda,p}(\rho),
\mathcal E_{\lambda,p}(\sigma)
\right)
\leq
(a+b)D_{\mathrm{tr}}(\rho,\sigma).
\label{eq:trace_distance_bounds}
\end{equation}    
\end{proposition}
\begin{proof}
Define $\Delta=\rho-\sigma$. Since the identity contribution cancels when taking the difference between the output states, we obtain
\begin{equation}
\mathcal E_{\lambda,p}(\rho)
-
\mathcal E_{\lambda,p}(\sigma)
=
a\Delta+b\operatorname{diag}(\Delta).
\label{eq:channel_state_difference}
\end{equation}
Decompose $\Delta$ into diagonal and off-diagonal components:
\begin{equation}
\Delta
=
\Delta_{\mathrm{diag}}
+
\Delta_{\mathrm{off}}.
\end{equation}
These components are orthogonal under the Hilbert--Schmidt inner product. Therefore,
\begin{equation}
\begin{aligned}
\left\|\mathcal E_{\lambda,p}(\Delta)\right\|_2^2
={}&
(a+b)^2\left\|\Delta_{\mathrm{diag}}\right\|_2^2\\
&+
a^2\left\|\Delta_{\mathrm{off}}\right\|_2^2\\
\geq{}&
a^2\|\Delta\|_2^2,
\end{aligned}
\label{eq:channel_hilbert_schmidt_bound}
\end{equation}
where $\|\cdot\|_2$ denotes the Hilbert--Schmidt norm.
For a traceless Hermitian matrix $X$, the trace norm satisfies
\begin{equation}
\|X\|_1\geq\sqrt{2}\|X\|_2.
\end{equation}
Furthermore, for two pure states,
\begin{equation}
\|\rho-\sigma\|_2
=
\sqrt{2}D_{\mathrm{tr}}(\rho,\sigma).
\end{equation}
Combining these relations gives
\begin{equation}
\begin{aligned}
D_{\mathrm{tr}}
\left(
\mathcal E_{\lambda,p}(\rho),
\mathcal E_{\lambda,p}(\sigma)
\right)
&=
\frac12\|\mathcal E_{\lambda,p}(\Delta)\|_1\\
&\geq
\frac{1}{\sqrt{2}}
\|\mathcal E_{\lambda,p}(\Delta)\|_2\\
&\geq
\frac{a}{\sqrt{2}}\|\Delta\|_2\\
&=
aD_{\mathrm{tr}}(\rho,\sigma).
\end{aligned}
\label{eq:trace_distance_lower_bound}
\end{equation}
For the upper bound, the triangle inequality gives
\begin{equation}
\begin{aligned}
\|\mathcal E_{\lambda,p}(\Delta)\|_1
&\leq
a\|\Delta\|_1
+
b\|\operatorname{diag}(\Delta)\|_1\\
&\leq
(a+b)\|\Delta\|_1,
\end{aligned}
\end{equation}
where the second inequality follows from the contractivity of the diagonal projection in trace norm.
Dividing by two completes the proof.
\end{proof}

The upper bound in \eqref{eq:trace_distance_bounds} also holds for mixed qutrit states, since its derivation does not require purity.

\begin{corollary}
\label{cor:bounds_attained}
For $b>0$, the lower bound in
\eqref{eq:trace_distance_bounds} holds with equality
if and only if $\rho$ and $\sigma$ have identical
computational-basis populations. The upper bound holds
with equality if and only if
$\|\operatorname{diag}(\rho-\sigma)\|_1
=\|\rho-\sigma\|_1$, that is, when the computational-basis
measurement preserves the trace distance.
\end{corollary}

\begin{proof}
Let $\Delta=\rho-\sigma$. If
$\operatorname{diag}(\Delta)=0$, then
\eqref{eq:channel_state_difference} gives
$\mathcal E_{\lambda,p}(\Delta)=a\Delta$,
so the lower bound is attained.
Conversely, for $b>0$, the Hilbert--Schmidt
inequality in \eqref{eq:channel_hilbert_schmidt_bound}
is strict whenever
$\operatorname{diag}(\Delta)\neq0$.
Hence, lower-bound equality requires identical
computational-basis populations.

For the upper bound, equality in
\eqref{eq:trace_distance_bounds} requires
$\|\operatorname{diag}(\Delta)\|_1=\|\Delta\|_1$,
since $b>0$.
Conversely, suppose this equality holds.
Let $H$ be the diagonal matrix whose entries
are the signs of the diagonal entries of $\Delta$.
Then $\|H\|_\infty\leq1$ and
\[
\operatorname{Tr}[H\Delta]
=\operatorname{Tr}[H\operatorname{diag}(\Delta)]
=\|\Delta\|_1.
\]
Consequently,
\[
\begin{aligned}
\|a\Delta+b\operatorname{diag}(\Delta)\|_1
&\geq
\operatorname{Tr}[H(a\Delta+b\operatorname{diag}(\Delta))]\\
&=(a+b)\|\Delta\|_1.
\end{aligned}
\]
The upper bound in \eqref{eq:trace_distance_bounds}
gives the reverse inequality, establishing equality.
\end{proof}

For the parameterization in \eqref{eq:qutrit}, the populations
are $\cos^2\alpha$, $\sin^2\alpha\cos^2\beta$, and
$\sin^2\alpha\sin^2\beta$. Within the admissible domain,
two states have identical populations exactly when they share
$\alpha$ and $\beta$ and differ only in their relative phases.
Such pairs attain the lower bound and are contracted by
exactly the factor $a$. For $b>0$, pairs with different
populations have a contraction factor strictly greater than
$a$. The upper bound is attained when the computational-basis
measurement preserves the trace distance between the input
states. Thus, the channel contracts differences between
states with identical populations more strongly than
differences involving changes in populations.

For the pure qutrit states in \eqref{eq:encoding}, the trace distance before the channel is
\begin{equation}
D_{\mathrm{tr}}(\rho(u),\rho(v))
=
\sqrt{
1-
|\langle\psi(q(u))|\psi(q(v))\rangle|^2
}.
\label{eq:pure_state_trace_distance}
\end{equation}

Applying Proposition~\ref{prop:trace_bounds} to every admissible parameter pair
in \eqref{eq:global_objective} gives
\begin{equation}
\boxed{
J_{\mathrm{global}}^{\mathcal E}[q]
\geq
a
\min_{\substack{0\leq u<v\leq 1\\
v-u\geq\delta}}
\sqrt{
1-
|\langle\psi(q(u))|
\psi(q(v))\rangle|^2
}.
}
\label{eq:global_distinguishability_lower_bound}
\end{equation}

This result provides a lower bound on global distinguishability after the channel in terms of the separation between the input states. When $a>0$, the bound is positive provided that every eligible pair of input states has nonzero trace distance.

Unlike the QFI path length bound in \eqref{eq:qfi_trace_bound}, this lower bound depends on the separation between the endpoint states rather than the length of the trajectory connecting them. Hence, a large QFI path length alone does not guarantee that states representing widely separated information values remain distinguishable.

For the channel family considered here, the bound also shows explicitly how the guaranteed minimum distinguishability depends on the depolarizing and dephasing parameters. The lower bound is attained for pairs that differ only in their relative phases (Corollary~\ref{cor:bounds_attained}), but its dependence on $a$ alone does not fully characterize the directional effects of dephasing.

\subsection{Contraction of quantum information geometry}
\label{sec:theory_qfi_contraction}

Quantum channels generally reduce the distinguishability of quantum states. For a family of states parameterized by $q$, the monotonicity of the symmetric logarithmic derivative QFI under completely positive, trace-preserving maps gives
\begin{equation}
F_{Q,\mathcal E}(q)
\preceq
F_{Q,0}(q),
\label{eq:qfi_contraction}
\end{equation}
where $\preceq$ denotes the positive semidefinite ordering. Thus, for any tangent direction $v$,
\begin{equation}
0\leq
v^{\mathsf T}F_{Q,\mathcal E}(q)v
\leq
v^{\mathsf T}F_{Q,0}(q)v.
\label{eq:directional_qfi_contraction}
\end{equation}
When the input state QFI metric is positive definite, we can define
\begin{equation}
W_{\mathcal E}(q)
=
F_{Q,0}(q)^{-1/2}
F_{Q,\mathcal E}(q)
F_{Q,0}(q)^{-1/2}.
\label{eq:relative_qfi_operator}
\end{equation}
The eigenvalues of $W_{\mathcal E}(q)$ are the generalized eigenvalues $\mu_k(q)$ introduced in \eqref{eq:qfi_generalized}. From \eqref{eq:qfi_contraction}, we obtain
\begin{equation}
0\leq\mu_k(q)\leq1,
\qquad k=1,\ldots,4.
\label{eq:qfi_eigenvalue_bounds}
\end{equation}
Each eigenvalue describes the fraction of the original QFI preserved along its corresponding generalized principal direction. If all four eigenvalues are equal, the channel reduces local distinguishability by the same factor in every tangent direction. If the eigenvalues differ, the contraction is anisotropic.

For example, consider the depolarizing channel in \eqref{eq:depolarizing}. For a pure qutrit input state, the output state has eigenvalues
\begin{equation}
s_1=1-\frac{2p}{3},
\qquad
s_2=s_3=\frac{p}{3}.
\end{equation}
Using the spectral representation of the QFI, the output metric is
\begin{equation}
F_{Q,\mathcal D_p}(q)
=
\frac{3(1-p)^2}{3-p}
F_{Q,0}(q).
\label{eq:depolarizing_qfi_metric}
\end{equation}
Consequently, all four generalized eigenvalues are equal:
\begin{equation}
\mu_k(q)
=
\frac{3(1-p)^2}{3-p},
\qquad k=1,\ldots,4.
\label{eq:depolarizing_qfi_eigenvalues}
\end{equation}
The depolarizing channel therefore produces isotropic contraction of the QFI metric for pure qutrit states. In contrast, the dephasing channel in \eqref{eq:dephasing} preserves diagonal populations while reducing off-diagonal coherences. Its effect on the QFI metric can therefore depend on the tangent direction.

The depolarizing channel also scales global distinguishability exactly. This yields a direct relation between the reference problem at $\lambda=0$ and the corresponding problem for the input states.

\begin{proposition}
\label{prop:depolarizing}

Let $\mathcal E=\mathcal D_p$ with $0\leq p<1$, and let $\mu_p=3(1-p)^2/(3-p)$. For every admissible trajectory $q$,
\begin{equation}
J_{\mathrm{local}}^{\mathcal D_p}[q]=\mu_p J_{\mathrm{local}}^{0}[q],
\qquad
J_{\mathrm{global}}^{\mathcal D_p}[q]=(1-p)J_{\mathrm{global}}^{0}[q],
\label{eq:depolarizing_objective_scaling}
\end{equation}
and the minimizing pair in \eqref{eq:global_objective}
is the same before and after the channel.
For the equal-weight objective $w=0.5$, the
constrained problem \eqref{eq:optimization_problem}
with $\mathcal E=\mathcal D_p$ has the same
maximizers as
\begin{equation}
\begin{aligned}
\max_{q\in\mathcal Q}\quad
&\frac{J_{\mathrm{local}}^{0}[q]}{R_{\mathrm{local}}}
+\kappa_p\frac{J_{\mathrm{global}}^{0}[q]}{R_{\mathrm{global}}}\\
\text{subject to}\quad
&L_0[q]=L_{\mathrm{ref}},
\end{aligned}
\label{eq:depolarizing_equivalent_problem}
\end{equation}
where
\begin{equation}
\kappa_p=\frac{3-p}{3(1-p)}\geq1
\label{eq:depolarizing_weight}
\end{equation}
increases strictly with $p$.    
\end{proposition}
\begin{proof}
For any two states, $\mathcal D_p(\rho)-\mathcal D_p(\sigma)=(1-p)(\rho-\sigma)$. Hence,
$D_{\mathrm{tr}}(\mathcal D_p(\rho),\mathcal D_p(\sigma))=(1-p)D_{\mathrm{tr}}(\rho,\sigma)$
for every parameter pair. The minimization in \eqref{eq:global_objective} is therefore scaled by $1-p$ without changing its minimizer. The local relation follows from \eqref{eq:depolarizing_qfi_metric} by integration along the trajectory. Substituting both relations into \eqref{eq:combined_objective} and dividing by $\mu_p/2>0$ gives the objective in \eqref{eq:depolarizing_equivalent_problem}. The constraint is unchanged because $L_0[q]$ is evaluated with the input state metric. Finally, $d\kappa_p/dp=2/\bigl(3(1-p)^2\bigr)>0$ and $\kappa_0=1$.
\end{proof}

Proposition~\ref{prop:depolarizing} shows that depolarizing
noise contracts the input state QFI metric isotropically
and scales all pairwise trace distances uniformly.
However, it changes the relative weighting of the local
and global objectives. 
The reference trajectory optimized at $\lambda=0$ is
therefore also a numerical solution of the corresponding
input state optimization problem with the global term
weighted by $\kappa_{p(0)}$. When $\lambda>0$, the dephasing component scales the diagonal and off-diagonal parts of $\rho-\sigma$ differently, as in \eqref{eq:channel_hilbert_schmidt_bound}. In that case, neither the trace distance nor the QFI metric scales uniformly, and the minimizing pair can depend on the channel.

For a smooth encoding trajectory, \eqref{eq:directional_qfi_contraction} also implies
\begin{equation}
J_{\mathrm{local}}^{\mathcal E}[q]
\leq
J_{\mathrm{local}}^{0}[q],
\label{eq:integrated_qfi_contraction}
\end{equation}
where both quantities are evaluated along the same input trajectory. Similarly, the QFI path length satisfies
\begin{equation}
L_{\mathcal E}(u_a,u_b)
\leq
L_0(u_a,u_b).
\label{eq:qfi_length_contraction}
\end{equation}

These inequalities describe how a fixed encoding trajectory is affected by noise. They do not determine which trajectory maximizes the objective in \eqref{eq:combined_objective}. In particular, channels with the same mean directional QFI ratio can have different generalized eigenvalue spectra and therefore affect candidate trajectories differently.
The numerical results in Section~\ref{sec:results} illustrate this distinction. The calibrated channels have the same mean directional QFI ratio over the reference ensemble, but their anisotropy and the relative performance of the investigated trajectories differ. Hence, matching average local QFI preservation does not imply equivalent encoding performance.

\begin{proposition}
\label{prop:budget_ceiling}
Let $N=\lfloor 1/\delta\rfloor$ and assume $L_{\mathrm{ref}}\leq N\pi$. Then every trajectory satisfying \eqref{eq:length_constraint} obeys
\begin{equation}
J_{\mathrm{global}}^{\mathcal E}[q]
\leq
\sin\!\left(\frac{L_{\mathrm{ref}}}{2N}\right)
\label{eq:budget_ceiling}
\end{equation}
for every channel $\mathcal E$.
\end{proposition}
\begin{proof}
Let $u_k=k\delta$ for $k=0,\ldots,N$. Each pair $(u_{k-1},u_k)$ satisfies $u_k-u_{k-1}=\delta$ and is therefore eligible in \eqref{eq:global_objective}. Hence, $J_{\mathrm{global}}^{\mathcal E}[q]\leq D_{\mathrm{tr}}(\rho_{\mathcal E}(u_{k-1}),\rho_{\mathcal E}(u_k))$. By \eqref{eq:qfi_trace_bound}, this gives $L_{\mathcal E}(u_{k-1},u_k)\geq 2\arcsin J_{\mathrm{global}}^{\mathcal E}[q]$ for each $k$. Summing over the $N$ disjoint segments and using \eqref{eq:qfi_length_contraction} gives
$2N\arcsin J_{\mathrm{global}}^{\mathcal E}[q]\leq L_{\mathcal E}(0,1)\leq L_0[q]=L_{\mathrm{ref}}$.
\end{proof}
 
For $\delta=0.1$ and the prescribed path length
$L_{\mathrm{ref}}$, the ceiling is
$\sin(L_{\mathrm{ref}}/20)\approx0.574$.
 The largest minimum trace distance observed in Table~\ref{tab:berg_global_results} is $0.2717$. The ceiling is therefore not tight for the investigated trajectory family. It nevertheless shows that the path length budget limits the achievable global distinguishability under every channel. Hence, the constraint in \eqref{eq:length_constraint} is a genuine resource constraint rather than a normalization.

\begin{corollary}
\label{cor:local_necessary}

Let $N=\lfloor 1/\delta\rfloor$ for $0<\delta\leq1$. Then
\begin{equation}
J_{\mathrm{local}}^{\mathcal E}[q]
\geq
\frac{4N}{\delta}\arcsin^2\!\bigl(J_{\mathrm{global}}^{\mathcal E}[q]\bigr)
\label{eq:local_necessary}
\end{equation}
for every channel $\mathcal E$ and every trajectory $q$.
\end{corollary}
\begin{proof}
Consider the $N$ disjoint intervals $[u_{k-1},u_k]$ of length $\delta$ from the proof of Proposition~\ref{prop:budget_ceiling}. On each interval, the Cauchy--Schwarz inequality gives
$L_{\mathcal E}(u_{k-1},u_k)^2\leq\delta\int_{u_{k-1}}^{u_k}f_{\mathcal E}(u)\,du$.
Since every pair $(u_{k-1},u_k)$ is eligible in \eqref{eq:global_objective}, the proof of Proposition~\ref{prop:budget_ceiling} gives $L_{\mathcal E}(u_{k-1},u_k)\geq2\arcsin J_{\mathrm{global}}^{\mathcal E}[q]$. Hence,
$\int_{u_{k-1}}^{u_k}f_{\mathcal E}(u)\,du\geq4\arcsin^2(J_{\mathrm{global}}^{\mathcal E}[q])/\delta$.
Summing over the $N$ intervals and using $f_{\mathcal E}\geq0$ on any remaining part of $[0,1]$ completes the proof.
\end{proof}

The bound uses the fact that $J_{\mathrm{global}}^{\mathcal E}[q]$ bounds the trace distance of every pair separated by at least $\delta$, not only the limiting pair. Corollary~\ref{cor:local_necessary} complements \eqref{eq:qfi_trace_bound}. Integrated local QFI does not guarantee global distinguishability, but a given minimum trace distance requires a minimum integrated local QFI. Hence, local QFI is necessary but not sufficient for global distinguishability. For the trajectory optimized at $\lambda=0.9$ and evaluated under that channel, $J_{\mathrm{global}}^{\mathcal E}=0.2430$ and $\delta=0.1$ give $J_{\mathrm{local}}^{\mathcal E}\geq24.1$, whereas the optimized trajectory attains $J_{\mathrm{local}}^{\mathcal E}=54.70$.

\subsection{Channel dependence of trajectory performance}
\label{sec:theory_channel_dependence}

We now examine how the quantum channel affects the relative performance of encoding trajectories. For a given channel $\mathcal E$, we compare admissible trajectories using the combined objective in \eqref{eq:combined_objective}, subject to the fixed geometric constraint in \eqref{eq:length_constraint}.

Consider two channels $\mathcal E_1$ and $\mathcal E_2$ and two admissible trajectories $q_a$ and $q_b$. The difference in their objective values under channel $\mathcal E$ is
\begin{equation}
\begin{aligned}
\Delta J_{\mathcal E}(q_a,q_b)
={}&J_{\mathcal E}[q_a]-J_{\mathcal E}[q_b]\\
={}&\frac{1}{2R_{\mathrm{local}}}
\left(
J_{\mathrm{local}}^{\mathcal E}[q_a]
-
J_{\mathrm{local}}^{\mathcal E}[q_b]
\right)\\
&+\frac{1}{2R_{\mathrm{global}}}
\left(
J_{\mathrm{global}}^{\mathcal E}[q_a]
-
J_{\mathrm{global}}^{\mathcal E}[q_b]
\right).
\end{aligned}
\label{eq:trajectory_objective_difference}
\end{equation}
The relative ordering of the two trajectories depends on the channel whenever the sign of this difference changes between $\mathcal E_1$ and $\mathcal E_2$. In particular, if
\begin{equation}
\Delta J_{\mathcal E_1}(q_a,q_b)>0,
\qquad
\Delta J_{\mathcal E_2}(q_a,q_b)<0,
\label{eq:trajectory_ranking_reversal}
\end{equation}
then neither trajectory is preferred under both channels.

The local contribution to \eqref{eq:trajectory_objective_difference} depends on the QFI metric evaluated along each trajectory. The global contribution depends on the minimum trace distance among eligible pairs of output states. Since these quantities respond differently to the channel, matching the mean directional QFI ratio over a reference ensemble does not imply that the objective differences are equal.

The bounds derived in Section~\ref{sec:theory_global_bounds} further show that the distinguishability of the output states depends on their separation before the channel and on the channel parameters. However, these bounds do not determine the ordering of arbitrary trajectories. In particular, the lower bound is attained only for specific state pairs (Corollary~\ref{cor:bounds_attained}), and different trajectories may have different pairs of states that determine their minimum trace distance.

The numerical comparison in Table~\ref{tab:berg_cross_channel} provides an example of the ranking reversal in \eqref{eq:trajectory_ranking_reversal}. The trajectory optimized for $\lambda=0$ achieves the larger objective under the isotropic channel, whereas the trajectory optimized for $\lambda=0.9$ achieves the larger objective under the anisotropic channel. The same ordering is observed for the minimum trace distance.

These results establish that the preferred trajectory between the two investigated solutions in the original $11$-parameter family depends on the channel. They also show why average QFI preservation alone is insufficient to identify the preferred encoding trajectory. The optimization must account for the QFI metric along the candidate trajectories and the finite separation between the corresponding output states.

\section{Discussion}
\label{sec:discussion}

The numerical results show that channel specific trajectory
optimization can improve global state distinguishability
even when the channels have matched mean directional QFI
ratios. The cross-channel comparisons further demonstrate
that the relative performance of the two investigated
trajectories depends on the channel. Thus,
matching ensemble average local information preservation
does not imply equivalent encoding performance.

Within the original $11$-parameter trajectory family,
the improvement in the combined objective is primarily
associated with increased global trace distance
separation, while integrated local QFI changes little.
The fixed unitary orientation experiment reveals an
additional contribution. For the best rotation,
approximately $61\%$ of the combined objective
improvement over the unrotated reference comes from
integrated local QFI. The rotation preserves the
intrinsic input state geometry while improving both
output information measures. The objective weight
analysis further reveals tradeoffs between local
sensitivity and global distinguishability. These
results support treating the two quantities as
complementary design criteria.

The constant input state QFI speed diagnostic in
Sec.~\ref{sec:supplementary} further shows that
distinguishability depends on how information values
are assigned along a trajectory. Reparameterization
preserves the geometric curve and its QFI path length
but changes integrated QFI and can change the
minimum trace distance under a fixed parameter-separation
constraint. The cross-channel results demonstrate that
parameter allocation can affect the relative performance
of different encodings. Thus, geometric trajectory shape
and parameterization are distinct aspects of encoding design.

The theoretical analysis clarifies this distinction.
The QFI path length bounds the trace distance between
two states from above but does not guarantee positive
separation between distant points along a trajectory.
A curve may have substantial geometric length while
approaching an earlier state. Proposition~\ref{prop:trace_bounds}
provides complementary channel-dependent contraction
bounds in terms of input state trace distance. Consequently,
local information geometry alone does not determine
global trajectory distinguishability.

The relationship between anisotropy and channel adaptation
must be interpreted within the calibrated channel family.
Increasing $\lambda$ changes both the directional QFI
spectrum and the relative contributions of depolarizing
and dephasing noise. The observed association between
anisotropy and improved channel specific performance
therefore does not establish anisotropy as an independent
causal factor. Moreover, the calibration matches a
selected ensemble average QFI ratio, not the full
distinguishability properties of the channels.

The numerical optimization is restricted to an
$11$-parameter family of pure qutrit trajectories under
a common input state QFI path length constraint.
The resulting solutions are not certified global optima,
and the continuous minimum distance calculations are
supported by multistart searches and independent
fine grid verification. The results therefore establish
numerical comparisons within the prescribed trajectory
family rather than optimality over the full manifold
$\mathbb{CP}^2$.

The formulation is kinematic, where $u$ represents encoded
information rather than physical evolution time.
Hamiltonian controls, state preparation constraints,
and measurement or decoding procedures are outside
the numerical model. Consequently, improved minimum
trace distance establishes better worst-pair state
distinguishability under the specified channels, but
does not directly establish improved reconstruction
performance for a complete receiver.

These findings motivate further analysis of geometric
conditions that guarantee global state separation
and of how channel-dependent information geometry
can guide encoding design beyond the investigated
qutrit trajectory family.

\section{Conclusion}
\label{sec:conclusion}

We investigated channel-dependent information geometry
and distinguishability of continuous quantum state
encoding trajectories using pure qutrit states.
Trajectory design combines integrated local QFI and
minimum finite-separation trace distance under a common
input state QFI path length constraint. The numerical
study compares calibrated channels with matched mean
directional QFI ratios but different anisotropic
properties.

Within the investigated $11$-parameter trajectory family,
channel specific optimization increases the minimum
trace distance by $41.9\%$ at $\lambda=0.9$ and
$\delta=0.1$, while integrated local QFI increases
by only $0.20\%$. A fixed $SU(3)$ rotation of the reference trajectory
preserves its input geometry and increases the combined
objective from $3.2519$ to $5.3660$, exceeding the
channel specific value by $30.5\%$. The objective weight
and cross-channel comparisons further demonstrate
tradeoffs between local sensitivity and global
distinguishability, as well as channel-dependent
differences in trajectory performance.

The theoretical analysis establishes bounds connecting
QFI path length, input state separation, and output state
trace distance. These bounds constrain achievable global
distinguishability without guaranteeing positive separation
from local QFI alone. Together, the analytical and numerical
results support treating local information geometry and
global state separation as complementary criteria for
quantum state encoding under noise. 

Further work should examine whether these findings
extend to other quantum channels and broader
trajectory families. A natural extension is to optimize geometric trajectory
shape and information parameter allocation jointly by
introducing explicit reparameterization degrees of freedom.

\begin{figure*}[t]
\centering
\subfloat[\label{fig:qfi_profile_input}]
{\includegraphics[width=0.48\textwidth]
{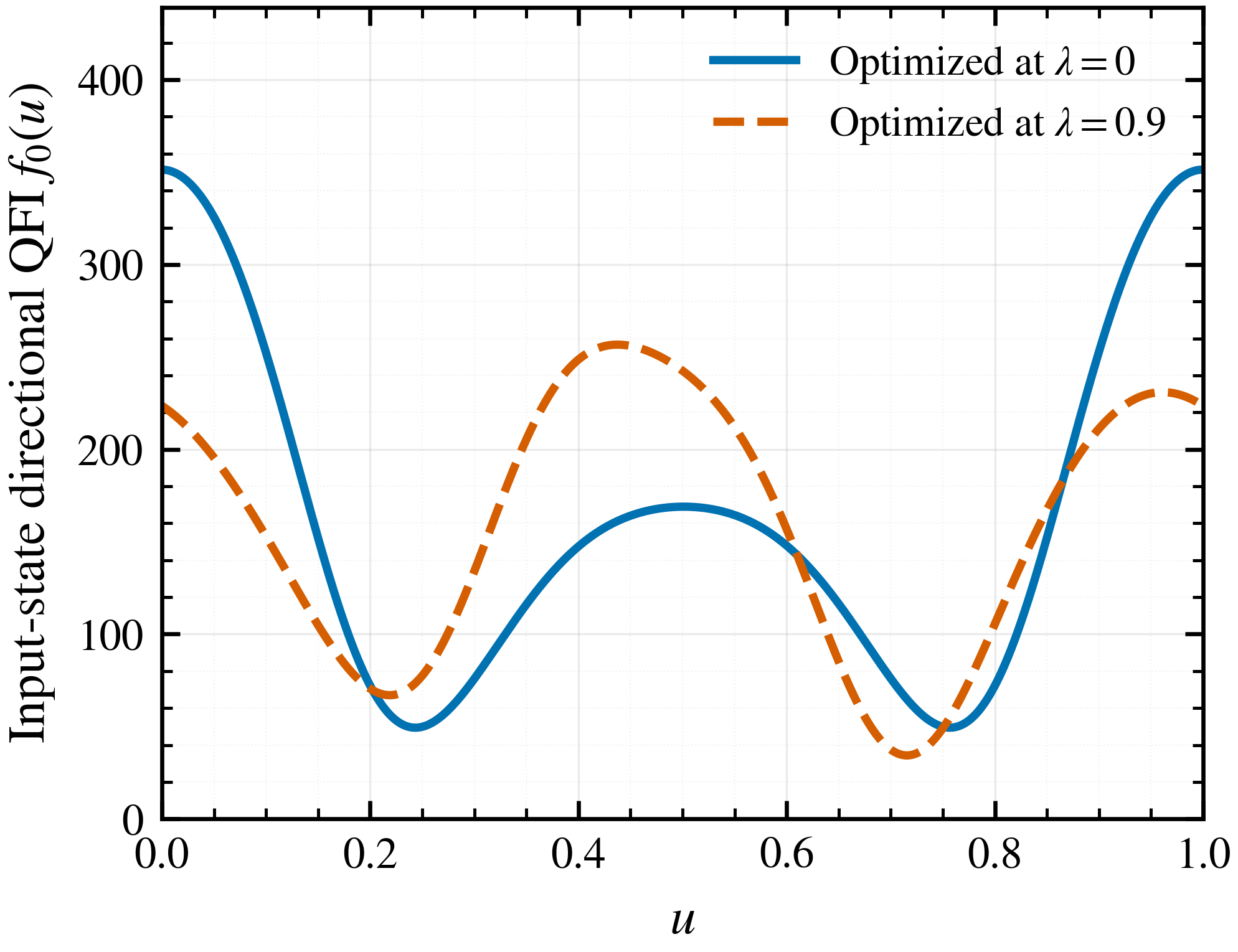}}
\hfill
\subfloat[\label{fig:qfi_profile_output}]
{\includegraphics[width=0.48\textwidth]
{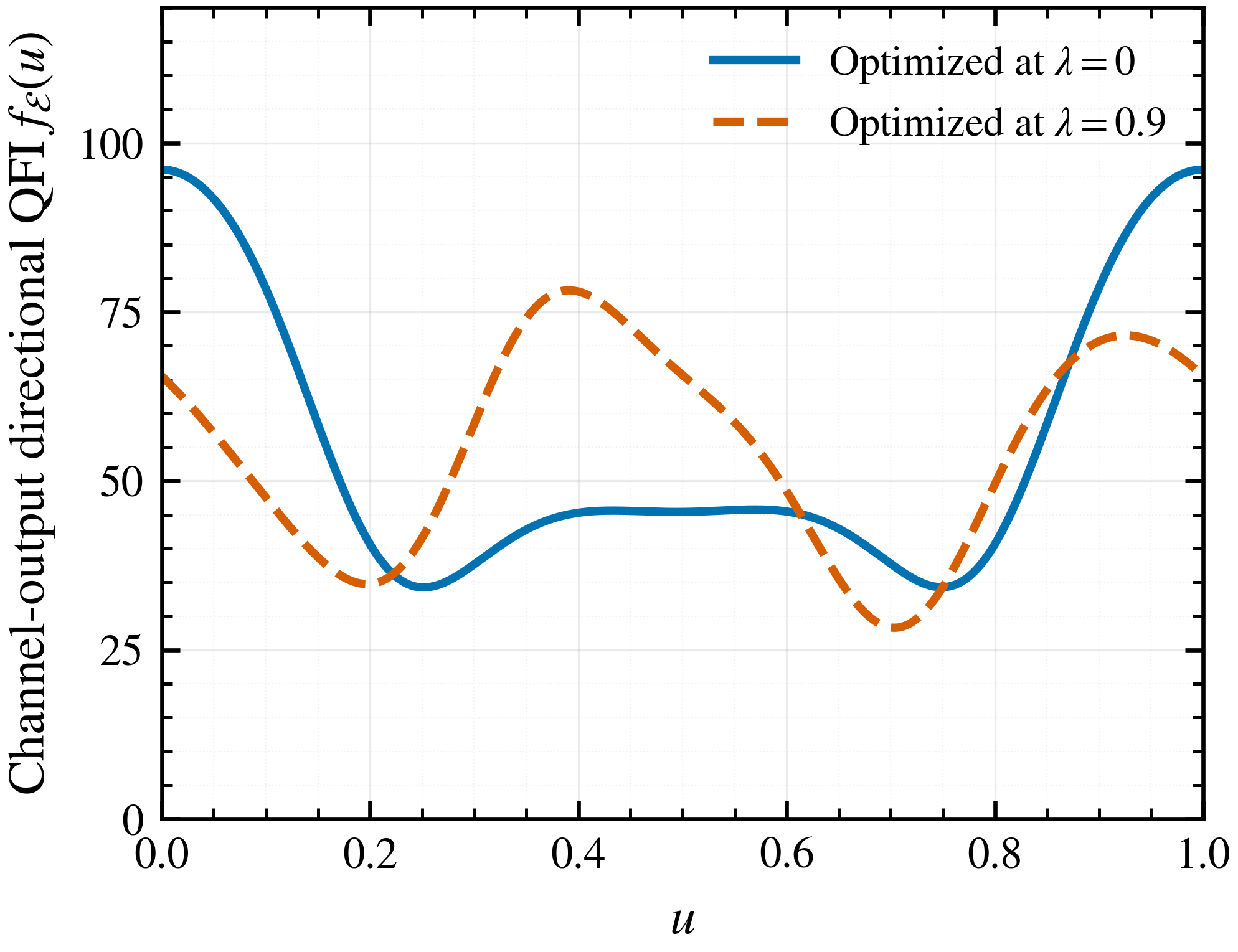}}

\subfloat[\label{fig:qfi_speed_lambda0}]
{\includegraphics[width=0.48\textwidth]
{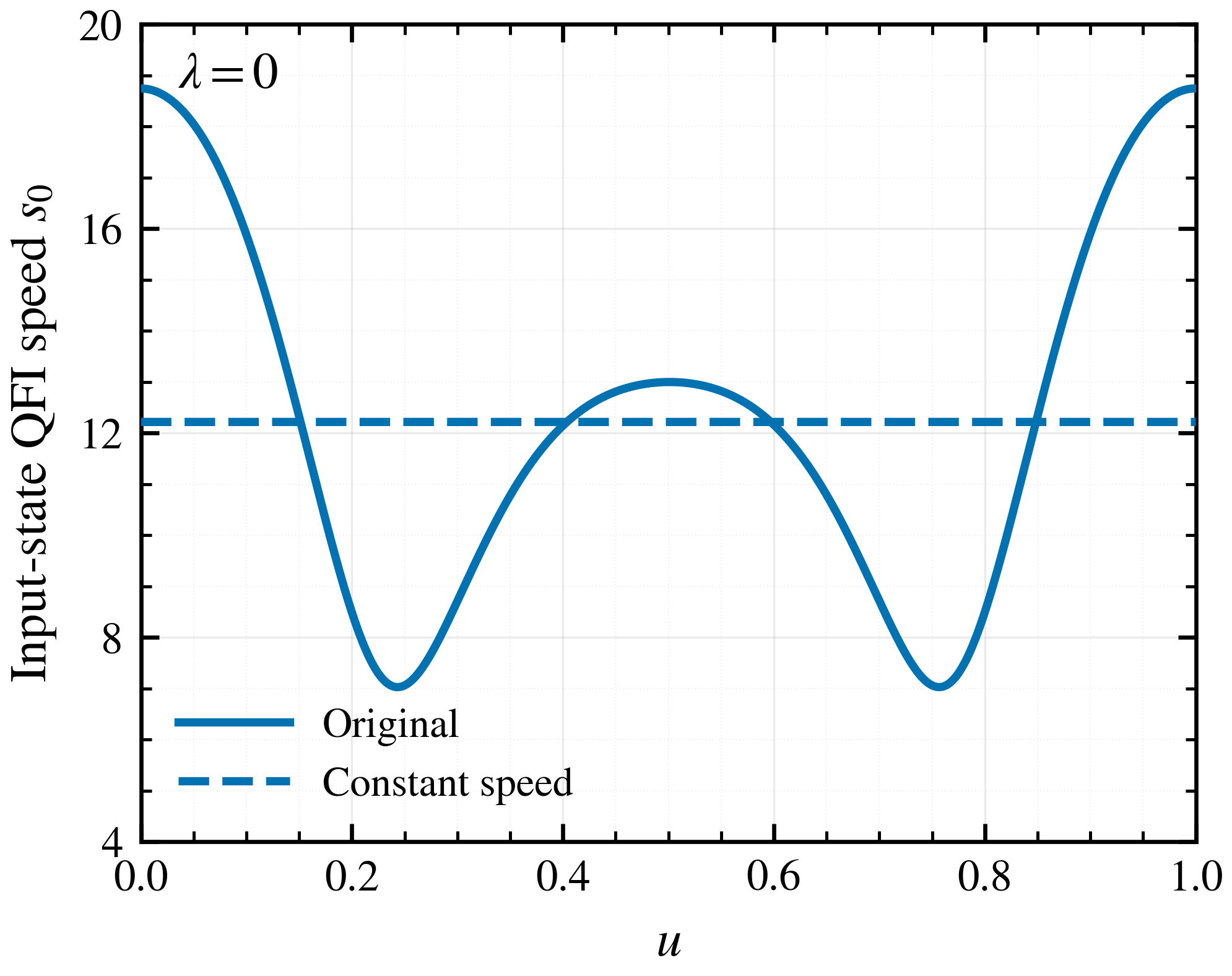}}
\hfill
\subfloat[\label{fig:qfi_speed_lambda09}]
{\includegraphics[width=0.48\textwidth]
{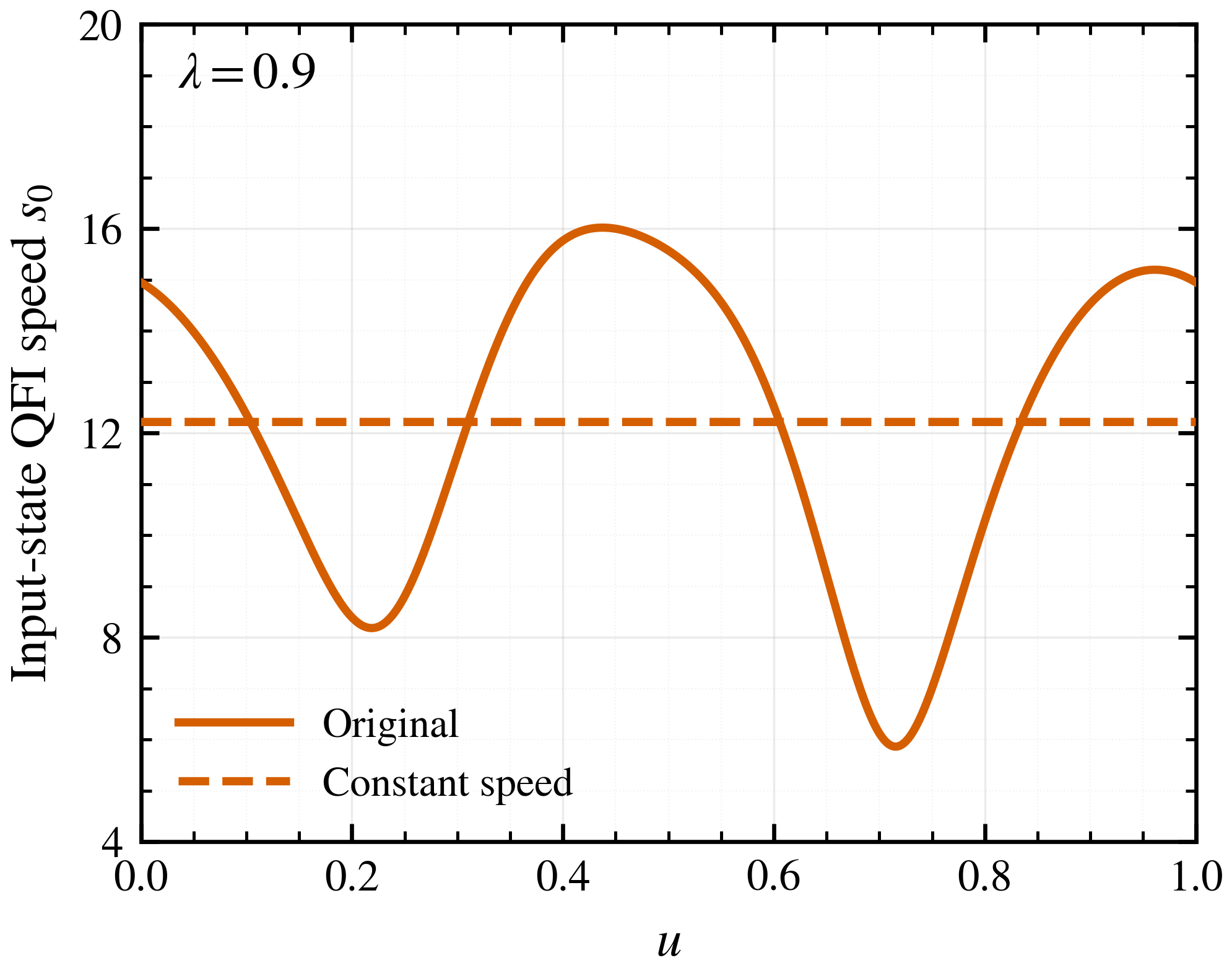}}
\vspace{-2mm}
\caption{Directional QFI and input state QFI speed
for trajectories optimized at $\lambda=0$ and $\lambda=0.9$.
(a) Input state directional QFI.
(b) Channel-output directional QFI, evaluated at $\lambda=0.9$.
(c,d) Input state QFI speed for trajectories optimized at
$\lambda=0$ and $\lambda=0.9$, respectively.
Solid curves show the original parameterizations,
while dashed curves show constant-speed reparameterizations
by normalized input state QFI arc length.
These preserve the geometric trajectories and their QFI
path lengths. For dashed curves, $u$ denotes normalized
input state QFI arc length.}
\label{fig:qfi_profiles}
\vspace{-5mm}
\end{figure*}
\begin{table}[b]
\centering
\caption{Sensitivity of continuous minimum trace distance
to the minimum parameter separation $\delta$. Both
trajectories are evaluated at $\lambda=0.9$.}
\label{tab:delta_sensitivity}
\begingroup
\setlength{\tabcolsep}{12pt}
\begin{tabular}{cccc}
\toprule
$\delta$ & Reference & For channel & Gain (\%) \\
\midrule
0.050 & 0.12099 & 0.12427 & 2.70 \\
0.075 & 0.17124 & 0.18465 & 7.83 \\
0.100 & 0.17124 & 0.24299 & 41.90 \\
0.125 & 0.17124 & 0.24299 & 41.90 \\
0.150 & 0.17124 & 0.24299 & 41.90 \\
0.200 & 0.17124 & 0.24299 & 41.90 \\\bottomrule
\end{tabular}
\endgroup
\end{table}

\section{Supplementary Material}
\label{sec:supplementary}

This section provides additional numerical diagnostics
of sensitivity to minimum parameter separation,
directional QFI profiles, and input state QFI
reparameterization. We also document the channel
calibration procedure, spectral anisotropy reference
states, optimized trajectory coefficients, and
fixed unitary orientation optimization and validation
to support reproducibility.

\subsection{Sensitivity to minimum parameter separation}

We evaluate the fixed trajectories optimized at
$\lambda=0$ and $\lambda=0.9$ under the calibrated
channel at $\lambda=0.9$, varying the minimum parameter
separation $\delta$.

Table~\ref{tab:delta_sensitivity} reports the continuous
minimum trace distances for six values of $\delta$.
At $\delta=0.1$, the long-range minimum of the channel
specific trajectory is only $1.46\times10^{-5}$ below
a competing minimum on the boundary $v-u=\delta$.
Reducing $\delta$ to $0.075$ makes a short-range
boundary pair limiting, reducing the relative
improvement over the reference to $7.83\%$.
At $\delta=0.05$, the improvement is $2.70\%$.

For the investigated thresholds $\delta\geq0.1$,
the long-range limiting pair remains unchanged
within numerical accuracy, and the improvement
is approximately $41.9\%$. Hence, the magnitude
of the advantage depends on $\delta$ and on whether
the minimum is determined by long-range self-approach
or short-range separation.

\subsection{Directional QFI sensitivity profiles}

Figs.~\ref{fig:qfi_profile_input} and
\ref{fig:qfi_profile_output} compare the directional
QFI profiles of the trajectories optimized at
$\lambda=0$ and $\lambda=0.9$, both evaluated under
the calibrated channel at $\lambda=0.9$.

The integrated input state QFI values are $161.6916$
and $158.3064$, respectively, while the corresponding
output state values are $54.5960$ and $54.7025$.
Thus, channel specific optimization increases integrated
output state QFI by only $0.20\%$, despite the much
larger improvement in minimum trace distance.
The profiles also illustrate how local sensitivity
is distributed along the encoding trajectories.

\subsection{Sensitivity to input state QFI reparameterization}

We examine the sensitivity of local and global
distinguishability to the parameterization of the encoding
trajectory. The trajectories optimized at $\lambda=0$
and $\lambda=0.9$ are reparameterized by normalized
input state QFI arc length to obtain constant input state
QFI speed. This transformation preserves the geometric
trajectory and its input state QFI path length, but changes
the assignment of information values along the trajectory.

Fig.~\ref{fig:qfi_speed_lambda0} and
Fig.~\ref{fig:qfi_speed_lambda09} compare the original
and constant speed profiles. The reparameterization
reduces the integrated input state QFI to approximately
$149.25$ for both trajectories, consistent with the
squared path length. Table~\ref{tab:constant_speed_sensitivity}
reports the corresponding changes in integrated
output state QFI and minimum trace distance under
both evaluation channels.
\begin{table}[t]
\centering
\caption{Sensitivity of integrated output state QFI and
continuous minimum trace distance to constant input QFI speed
reparameterization. The original and constant speed
parameterizations follow the same geometric trajectory,
with minimum parameter separation $\delta=0.1$.}
\label{tab:constant_speed_sensitivity}
\setlength{\tabcolsep}{6pt}
\begin{tabular}{cccccc}
\toprule
$\lambda_{\mathrm{opt}}$ &
$\lambda_{\mathrm{eval}}$ &
\multicolumn{2}{c}{$J_{\mathrm{local}}$} &
\multicolumn{2}{c}{$J_{\mathrm{global}}$} \\
\cmidrule(lr){3-4}
\cmidrule(lr){5-6}
& & Original & Constant & Original & Constant \\
\midrule
0.0 & 0.0 & 111.42 & 102.85 & 0.27153 & 0.27153 \\
0.0 & 0.9 &  54.60 &  54.13 & 0.17124 & 0.17124 \\
0.9 & 0.0 & 109.09 & 102.85 & 0.22780 & 0.27917 \\
0.9 & 0.9 &  54.70 &  54.63 & 0.24299 & 0.24299 \\
\bottomrule
\end{tabular}
\end{table}

The effect on global distinguishability depends on the
trajectory and evaluation channel. In particular, the
minimum trace distance of the trajectory optimized at
$\lambda=0.9$, evaluated at $\lambda=0$, increases from
$0.2278$ to $0.2792$, a relative improvement of
$22.5\%$. The other evaluations show substantially
smaller changes in minimum trace distance.

The reparameterized trajectory originally optimized at
$\lambda=0.9$ achieves a minimum trace distance of
$0.27917$ under the isotropic channel, exceeding the
$0.27153$ obtained by the original $\lambda=0$ reference.
However, its combined objective remains lower than that
of the original reference ($5.6076$ versus $5.7061$).

When both trajectories are reparameterized to constant
input state QFI speed, their integrated output QFI under
the isotropic channel is approximately $102.85$.
The trajectory originally optimized at $\lambda=0.9$
achieves the larger minimum trace distance ($0.27917$
versus $0.27153$) and hence the larger combined objective.
Under the anisotropic channel at $\lambda=0.9$, the same
trajectory also achieves larger local and global objectives.
Thus, the ranking reversal in
Table~\ref{tab:berg_cross_channel} applies to the original
parameterizations, while the constant-speed comparison
favors the trajectory originally optimized at $\lambda=0.9$
under both evaluation channels.

These results demonstrate that global distinguishability
under the fixed parameter-separation constraint
$v-u\geq\delta$ depends on the allocation of information
values along the geometric trajectory. The reparameterized
trajectories are not required to belong to the original
$11$-parameter family and are used only to diagnose this
dependence, without further trajectory optimization.

\subsection{Channel Calibration and Reference Ensemble}
\label{sec:supp_channel_calibration}

The reference ensemble used for channel calibration
consists of 48 deterministic pure qutrit states.
We generate the states using all combinations of
\begin{equation}
\alpha,\beta\in
\operatorname{linspace}(0.25,\pi/2-0.25,4)
\end{equation}
and the three phase pairs
\begin{equation}
(\theta_1,\theta_2)\in
\{(0.2,0.7),(0.7,1.3),(1.2,0.4)\}.
\end{equation}
This gives $4\times4\times3=48$ states. For each state, we generate 32 tangent directions
using NumPy's PCG64 random number generator with
seed $12012$. The raw directions are sampled as
$\bm{z}\sim\mathcal{N}(\bm{0},I_4)$ and normalized
using the input state QFI metric:
\begin{equation}
\bm{v}=
\frac{\bm{z}}
{\sqrt{\bm{z}^{\mathsf T}F_{Q,0}(q)\bm{z}}}.
\end{equation}
The random number generator is initialized once,
and directions are generated sequentially in the
state enumeration order.

We calibrate $p(\lambda)$ by solving
\eqref{eq:channel_calibration} using bounded
Brent root finding on $[0,1]$ with an absolute
tolerance of $2\times10^{-14}$. The calibration
target is $r^\star=0.6890823133393655$. 
The calibrated probabilities reproduce the
full precision calibration target with a maximum
absolute deviation of $4.0\times10^{-15}$.

\subsection{Optimized Trajectory Coefficients}
\label{sec:supp_trajectory_coeff}

For reproducibility, we report the coefficients of the
two trajectories used in the principal cross-channel
comparisons. The parameter order follows the
11-parameter trajectory representation in
Section~\ref{sec:methodology}. Table~\ref{tab:trajectory_coefficients}
reports the optimized trajectory coefficients for the
calibrated $\lambda=0$ and $\lambda=0.9$ channels.
The corresponding calibrated depolarizing parameters are $p(0) = 0.19770982$ and $p(0.9) = 0.44409286$. Both trajectories satisfy the input-state QFI path length constraint specified in \eqref{eq:length_constraint}.

\begin{table}[t]
\centering
\caption{Optimized trajectory coefficients for the
calibrated $\lambda=0$ and $\lambda=0.9$ channels.
Rows follow the parameter order defined in
Sec.~III A.}
\label{tab:trajectory_coefficients}
\begingroup
\small
\setlength{\tabcolsep}{22pt}
\begin{tabular}{rr}
\toprule
\multicolumn{1}{c}{$\bm{c}_0$} & \multicolumn{1}{c}{$\bm{c}_{0.9}$} \\
\midrule
 0.95388929 &  1.07000000 \\
 0.57924038 &  0.75835356 \\
 0.35000000 &  0.35000000 \\
 0.35000000 &  0.35000000 \\
 1.57578693 & -1.92099414 \\
 1.56510635 & -1.39886839 \\
 4.32384394 &  4.71238821 \\
 4.71238898 &  4.71223732 \\
-1.52564475 &  1.57079633 \\
 1.57076445 & -1.57079633 \\
 0.00088802 &  0.37434690 \\
\bottomrule
\end{tabular}
\endgroup
\end{table}

\begin{table}[b]
\centering
\caption{Fixed reference states used for spectral anisotropy evaluation.}
\label{tab:anisotropy_states}
\small
\setlength{\tabcolsep}{13pt}
\begin{tabular}{lcccc}
\toprule
State & $\alpha$ & $\beta$ & $\theta_1$ & $\theta_2$ \\
\midrule
Balanced & $\pi/4$ & $\pi/4$ & 0.7 & 1.3 \\
P0-enhanced & 0.55 & 0.70 & 0.4 & 1.0 \\
P1-enhanced & 1.00 & 0.35 & 0.9 & 1.6 \\
P2-enhanced & 0.85 & 1.10 & 1.2 & 0.5 \\
Asymmetric & 0.68 & 1.00 & 0.2 & 1.8 \\
\bottomrule
\end{tabular}
\end{table}

\subsection{Spectral Anisotropy Reference States}
\label{sec:supp_anisotropy_states}

The spectral anisotropy statistic in
\eqref{eq:spectral_anisotropy} is evaluated at five
fixed reference states, specified in
Table~\ref{tab:anisotropy_states}. All coordinates
are in radians, following the qutrit representation
in \eqref{eq:qutrit}. At each reference state, we compute the four
generalized QFI eigenvalues. The statistic is the
equal-weight average of the five locally normalized
spectral spreads, as defined in
\eqref{eq:spectral_anisotropy}. These fixed states
are distinct from the 48-state channel calibration
ensemble.

\subsection{Fixed Unitary Orientation Optimization and Numerical Validation}
\label{sec:supp_fixed_unitary}

The fixed unitary baseline applies a common $U\in SU(3)$
to every state of the saved reference trajectory,
\begin{equation}
\rho_U(u)=U\rho_{\rm ref}(u)U^\dagger.
\end{equation}
We parameterize the unitary using the conventional
Gell-Mann generators $\{\Lambda_a\}_{a=1}^{8}$,
\begin{equation}
U(\bm{x})=
\exp\left(-\frac{i}{2}\sum_{a=1}^{8}x_a\Lambda_a\right),
\qquad x_a\in[-4\pi,4\pi].
\end{equation}
The optimization maximizes a numerical approximation
of the combined objective $J$ under the calibrated
$\lambda=0.9$ channel, using $\delta=0.1$ and the
input-state QFI length $L_{\rm ref}$.

The search consists of four differential evolution
runs with seeds $26101$--$26104$ and one additional
SLSQP search initialized at the identity.
Differential evolution uses the best1bin strategy,
population multiplier 16, 100 generations,
mutation range $(0.5,1.0)$, and recombination
constant $0.7$. Local SLSQP refinement uses at most
$400$ iterations and an objective tolerance of $10^{-11}$.
All searches optimize the combined objective rather
than minimum trace distance separately.

\begin{table}[t!]
\centering
\caption{Verified fixed unitary orientation candidates
under the calibrated $\lambda=0.9$ channel.
Labels 26101--26104 denote the differential evolution
random seeds. The identity-initialized row is an
SLSQP-optimized rotation. Integrated QFI values
are evaluated using converged quadrature.}
\label{tab:supp_fixed_unitary}
\begingroup
\small
\setlength{\tabcolsep}{10pt}
\begin{tabular}{lccc}
\toprule
Initialization & $J_{\rm local}^{\mathcal E}$ &
$D_{\min}$ & $J$ \\
\midrule
Identity + SLSQP & 108.11 & 0.24251 & 5.287 \\
26101 & 116.29 & 0.22542 & 5.263 \\
26102 & 113.33 & 0.23950 & \textbf{5.366} \\
26103 & 109.29 & \textbf{0.24499} & 5.342 \\
26104 & 116.86 & 0.22347 & 5.253 \\
\bottomrule
\end{tabular}
\endgroup
\end{table}

Table~\ref{tab:supp_fixed_unitary} reports the five
verified candidates. The integrated output QFI values were reevaluated
using converged Gauss--Legendre quadrature rather
than the original $25$-point trapezoidal rule.
For the two selected rotations, $256$- and $1024$-point
Gauss--Legendre results agree to the reported
precision and were independently confirmed by
adaptive quadrature. The corrected values are
reported in Tables~\ref{tab:fixed_unitary}
and~\ref{tab:supp_fixed_unitary}.
Run $26102$ achieves the largest
combined objective, while run $26103$ achieves the
largest minimum trace distance among these candidates.
Both were obtained by maximizing $J$.
For reproducibility, Table~\ref{tab:gell_mann_coefficients}
reports the optimized Gell-Mann coefficients for
the two selected fixed unitary candidates.

\begin{table}[b]
\centering
\caption{Optimized Gell-Mann coefficients for
the fixed unitary candidates $26102$ and $26103$.
Rows follow the generator order in the unitary
parameterization.}
\label{tab:gell_mann_coefficients}
\begingroup
\small
\setlength{\tabcolsep}{35pt}
\begin{tabular}{rr}
\toprule
\multicolumn{1}{c}{$\bm{x}_{26102}$} &
\multicolumn{1}{c}{$\bm{x}_{26103}$} \\
\midrule
-1.09620391 &   5.38571099 \\
-7.46395983 & -11.41756820 \\
 0.14320657 &   2.05194264 \\
 9.56603432 & -12.12477517 \\
 3.88102733 &  -6.41819938 \\
 5.44720953 &  -6.20346344 \\
 5.68005717 &  -6.91379887 \\
 0.88507997 &  -5.85907622 \\
\bottomrule
\end{tabular}
\endgroup
\end{table}

The final minimum distance calculation uses a $256$-point coarse search, $16$ interior multistarts,
$12$ boundary multistarts, and local refinement. Results are independently checked on a $1601$-point
grid and against an independent trace distance calculation using singular value decomposition (SVD). Across the five candidates, the fine grid minimum exceeds the continuous minimum by less than $9.4\times10^{-7}$.

The maximum numerical errors across these candidates are $1.55\times10^{-15}$ for unitarity,
$1.22\times10^{-15}$ for the determinant, and $1.78\times10^{-15}$ for pairwise input-state
trace-distance invariance. Independent integration of the density-matrix derivatives confirms
input-state QFI length invariance under all five rotations to within $2.14\times10^{-13}$.
The converged length of the unrotated reference trajectory is $12.21685844$, corresponding to
a relative deviation of $6.36\times10^{-7}$ from the prescribed length budget. This deviation
reflects the quadrature accuracy of the original constraint evaluation, rather than a failure
of unitary invariance. Independent SVD evaluations agree with the reported minimum trace distances
to within $1.12\times10^{-16}$.

All five SLSQP refinements terminated successfully. The four differential evolution searches reached their generation limit before local refinement. The results therefore provide a verified numerical multistart baseline, not a certified global optimum over $SU(3)$.

The depolarizing channel is invariant under fixed unitary rotations. Hence, all rotated copies of the reference trajectory have the same combined objective at $\lambda=0$. Under the anisotropic channel at $\lambda=0.9$, both selected rotations outperform the channel specific trajectory in the combined objective. The fixed unitary orbit extends beyond the original 11-parameter trajectory family. Therefore, these results do not contradict the earlier optimization within that family, but demonstrate the importance of trajectory orientation relative to the channel.

\acknowledgments

This work was supported by the Research Council of Norway. The authors used OpenAI ChatGPT-6 and Anthropic Claude Opus 5.6 for drafting, editing, and reviewing the manuscript. The authors take full responsibility for the content of the paper.

\bibliography{berg}
\end{document}